\documentclass[twocolumn]{aastex701}
\usepackage{amsmath}
\usepackage{subcaption}
\shorttitle{Fast Radio Burst Predominantly Trace Star Formation}
\shortauthors{Ma, Mo, Zhu, Yu, \& Feng.}
\begin{document}

\title{Fast Radio Bursts Predominantly Trace Star Formation: Hints from Host-Galaxy Demographics with Forward Modeling }

\author{Zitao Ma}
\email{mazt@mail2.sysu.edu.cn}
\affil{School of Physics and Astronomy, Sun Yat-Sen University, Zhuhai campus, No. 2, Daxue Road \\
Zhuhai, Guangdong, 519082, China}
\affil{CSST Science Center for the Guangdong-Hong Kong-Macau Greater Bay Area, Daxue Road 2, 519082, Zhuhai, China}

\author[0009-0002-7199-8018]{Jian-Feng Mo}
\email[show]{mojf5@mail.sysu.edu.cn}
\affil{School of Physics and Astronomy, Sun Yat-Sen University, Zhuhai campus, No. 2, Daxue Road \\
Zhuhai, Guangdong, 519082, China}
\affil{CSST Science Center for the Guangdong-Hong Kong-Macau Greater Bay Area, Daxue Road 2, 519082, Zhuhai, China}

\author[0000-0002-1189-2855]{Weishan Zhu}
\email[show]{zhuwshan5@mail.sysu.edu.cn}
\affil{School of Physics and Astronomy, Sun Yat-Sen University, Zhuhai campus, No. 2, Daxue Road \\
Zhuhai, Guangdong, 519082, China}
\affil{CSST Science Center for the Guangdong-Hong Kong-Macau Greater Bay Area, Daxue Road 2, 519082, Zhuhai, China}

\author[0009-0001-6368-2833]{Guangyao Yu}
\email{yugy9@mail2.sysu.edu.cn}
\affil{School of Physics and Astronomy, Sun Yat-Sen University, Zhuhai campus, No. 2, Daxue Road \\
Zhuhai, Guangdong, 519082, China}
\affil{CSST Science Center for the Guangdong-Hong Kong-Macau Greater Bay Area, Daxue Road 2, 519082, Zhuhai, China}

\author{Long-Long Feng}
\email{flonglong@mail.sysu.edu.cn}
\affil{School of Physics and Astronomy, Sun Yat-Sen University, Zhuhai campus, No. 2, Daxue Road \\
Zhuhai, Guangdong, 519082, China}
\affil{CSST Science Center for the Guangdong-Hong Kong-Macau Greater Bay Area, Daxue Road 2, 519082, Zhuhai, China}

%\collaboration{all}{The Terra Mater collaboration}

\begin{abstract}
The origins of fast radio bursts (FRBs) remain uncertain. With more than one hundred FRBs now associated with host galaxies, host-galaxy demographics provide a powerful tool for constraining FRB progenitor models. In this work, we compile a literature sample of localized FRB hosts and uniformly infer their stellar masses and star formation rates (SFRs) using \texttt{Prospector}, retaining 69 hosts for population-level analysis. Using the TNG100-1 cosmological hydrodynamical simulation, we test four FRB occurrence-rate prescriptions that trace instantaneous SFR, surviving stellar mass, a mixture of both, or a finite-delay distribution dependent on past star-formation history. After applying dust attenuation and optical magnitude cuts, the one-dimensional stellar-mass cumulative distribution functions favor the pure-SFR prescription over stellar-mass-weighted models. We then perform redshift-stratified forward modeling with \texttt{frbpoppy}, generating mock FRB redshifts, assigning TNG100-1 hosts under each rate prescription, and applying both radio and optical selection criteria. Comparing the selected mock and observed hosts in the two-dimensional stellar mass--SFR plane via the maximum mean discrepancy (MMD) statistic, we find that a finite-delay model with a characteristic timescale of order a few hundred Myr consistently provides the closest match, whereas the pure stellar-mass model yields the poorest agreement. This ranking remains stable under reasonable variations of the redshift-bin boundaries. These results suggest that FRB occurrence is strongly connected to relatively recent star formation, while a strictly instantaneous SFR-tracing prescription may be insufficient to describe the full host-galaxy population.
\end{abstract}


\section{INTRODUCTION} 

Since the discovery of fast radio bursts (FRBs) in 2007 \citep{lorimer5851science}, the number of detected events has grown rapidly, exceeding 3,000 over the past two decades \citep{2026ApJS..283...34C}. As most FRBs are extragalactic sources, they are potentially powerful tools for probing the cosmic baryon budget (e.g.\citealt{2014ApJ...780L..33M,2020Natur.581..391M}), the baryon distribution in the cosmic web (\citealt{2018ApJ...865..147Z,2021ApJ...906...95Z,MoEtAl2025}), and the cosmic reionization history. However, the physical origin of FRBs remains an open question (\citealt{2019ARA&A..57..417C,2023RvMP...95c5005Z}), although a wide variety of FRB progenitor channels have been proposed, including young magnetars \citep{2017ApJ...841...14M}, compact-object mergers \citep{2013PASJ...65L..12T}, and delayed channels associated with older stellar populations \citep{2019MNRAS.485.4091M} (for recent reviews, see \citealt{2019PhR...821....1P,petroff2022fast}). 

The properties of FRB host galaxies, such as their stellar masses, star formation rates, and stellar populations, provide an important avenue for constraining the nature of FRB progenitors \citep{2023ApJ...954...80G}. The first robust host-galaxy association was established for the repeating FRB 20121102 \citep{2017Natur.541...58C,2017ApJ...834L...7T}, followed by interferometric localizations of non-repeating FRBs such as FRB 20180924 and FRB 20190523 \citep{2019Sci...365..565B,2019Natur.572..352R}.
\cite{2020ApJ...903..152H} analyzed the properties of 10 securely associated FRB hosts and ruled out progenitor models that strictly trace stellar mass in galaxies, although the statistical constraints were limited by the small sample size. In recent years, the localization capabilities of radio interferometric arrays have advanced substantially, enabling more than 100 FRBs to be precisely localized and associated with host galaxies to date \citep{2025MNRAS.544.2870S}.

However, recent statistical studies of the FRB population and its host galaxies still yield discrepant conclusions regarding progenitor models. Some analyses find that the FRB occurrence rate approximately traces ongoing star formation, favoring relatively young progenitors such as magnetars formed through core-collapse supernovae \citep[e.g.,][]{2022MNRAS.510L..18J,2023ApJ...954...80G,2024Natur.635...61S_jinshuxianyan}. In contrast, other population studies disfavor a simple star-formation-tracing scenario and instead suggest a substantial contribution from older stellar populations or progenitors with significant delays relative to star formation \citep[e.g.,][]{2022ApJ...924L..14Z}. 

An intermediate picture has also emerged in which FRBs arise from a broad distribution of delay times. Previous studies of host galaxies have revealed that the majority of FRB reside in star-forming hosts, but a small fraction reside in low-SFR, green-valley, or quiescent systems \citep[e.g.,][]{2020ApJ...903..152H,2026ApJ...996...78H}. The occurrence of FRBs in both actively star-forming and quiescent galaxies motivates models that allow for a range of delay times between star formation and FRB activity, potentially involving multiple progenitor channels. For instance, \citet{2024ApJ...967...29L} inferred delay times ranging from $\sim100$ Myr to $\gtrsim2$ Gyr, while \citet{2026ApJ...996...78H} favored a two-component model in which the FRB occurrence rate traces both star formation and stellar mass.

Comparing the physical properties of an expanded FRB host-galaxy sample against those of the general galaxy population provides a direct means of evaluating whether the FRB occurrence rate preferentially traces the instantaneous SFR, surviving stellar mass, or star-formation histories convolved with a finite delay time distribution. Crucially, however, the observed distribution of FRB host galaxies is not identical to the intrinsic distribution of FRB progenitor environments. Radio selection effects can suppress the detection of bursts with large dispersion measures or strong pulse broadening, which are expected to be more common along sightlines passing through dense regions of the host galaxy \citep{10.1093/mnras/stz1666}. As a result, FRBs occurring in galaxy centers or highly star-forming regions may be systematically under-detected, potentially biasing the observed projected-offset distribution toward larger offsets \citep{2021arXiv211207639S}. Additionally, optical follow-up and host-identification selection effects can bias the observed host-galaxy sample, since faint, dusty, or high-redshift hosts may be more difficult to detect or securely associate with localized FRBs \citep[e.g.,][]{2023MNRAS.525..994M,2022AJ....163...69B}. Therefore, a forward-modeling approach incorporating the selection effects is required to connect the observed FRB host population to the intrinsic FRB occurrence distribution.

In this paper, we aim to connect the observed FRB host-galaxy population to the intrinsic FRB occurrence rate by systematically modeling the FRB distribution across galaxies under different progenitor scenarios, i.e., tracing the instantaneous star formation rate (SFR), the surviving stellar mass, a mixture of both, or star-formation histories convolved with finite delay time distribution. We account for both radio and optical selection effects to construct mock host-galaxy distributions. Our analysis is based on the TNG100 cosmological hydrodynamical simulation, combined with the radio population-synthesis framework \texttt{frbpoppy}. We compare the simulated and observed host populations using one-dimensional cumulative distribution functions (CDFs) and their distributions in the stellar mass–SFR plane to identify the progenitor models most consistent with the observations.

This paper is organized as follows. Section~\ref{sec:style} describes the compiled observational host sample and the uniform derivation of host-galaxy properties with \texttt{Prospector}.  Section~\ref{sec:tng_weighting} introduces the TNG100 simulation and sample, FRB occurrence-rate prescriptions, and one-dimensional CDF analysis. Section~\ref{sec:frbpoppy} presents the event forward-modeling framework, including mock FRB assignment, radio selection using \texttt{frbpoppy}, optical host-galaxy selection, and the two-dimensional comparison between simulated and observed hosts in the stellar mass–SFR plane. Section~\ref{sec:discussion} discusses the implications of our results for FRB progenitor channels, residual redshift dependence, and the limitations of our analysis. Finally, Section~\ref{sec:conclusion} summarizes our main conclusions.

\section{Observational Sample and Host-Galaxy Properties} \label{sec:style}
\subsection{Localized FRB Sample}
We compiled an initial sample of 140 localized FRBs with reported host galaxies from the literature. It includes 41 FRBs localized with ASKAP \citep{2023PASA...40...29L,2022AJ....163...69B,2019Sci...365..565B,2019Sci...366..231P,2020ApJ...903..152H,2021ApJ...919L..23F,2023ApJ...948...67B,2025PASA...42...36S,2024ApJ...963L..34G,2024ATel16468....1B} and 40 FRBs localized by the DSA-10 and DSA-110 \citep{2019Natur.572..352R,2023ApJ...949L...3R,2024ApJ...967...29L,2024Natur.635...61S_jinshuxianyan,2025NatAs...9.1226C}. We further included 43 FRBs associated with CHIME localization programs \citep{2023ApJ...950..134M,2020Natur.577..190M,2021ApJ...919L..24B,2024ApJ...971L..51B,2024ApJ...961...99I,2022Natur.602..585K,2024NatAs...8.1429C,2025ApJ...979L..21S,2025ApJ...989L..48C,2026MNRAS.547ag206S,2025ApJS..280....6C,2026ApJ..1000L..53P}. In addition, a total of 13 FRBs localized by MeerKAT and VLA were included in this work \citep{2020ApJ...899..161L,2024MNRAS.527.3659D,2023MNRAS.524.2064C,2024MNRAS.533.3174T,2024MNRAS.532.3881R,2026MNRAS.545f2144P,2025ApJ...993..221A}. Three additional FRBs from other studies were also included \citep{2017Natur.541...58C,2022AJ....163...69B,2022Natur.606..873N}.

To construct a sample suitable for uniform SED fitting and population analysis, we applied the following selection criteria: (i) a secure FRB--host association, corresponding to a host-association probability of \(P_{\rm host}\geq0.90\) where such a probability was available; (ii) at least four valid photometric measurements for the host galaxy; and (iii) availability of the redshift and other measurements required for 
the subsequent SED-fitting and population analysis in public databases or the published literature. FRBs that did not satisfy these requirements were excluded. After applying these criteria, 69 FRB host galaxies were retained for the subsequent analysis, including the SED fitting with \texttt{Prospector} and the progenitor model evaluations.

\subsection{SED Fitting} \label{sec:prospector}

Stellar masses and SFRs of FRB host galaxies can be inferred using different methods, among which spectral energy distribution (SED) fitting is one of the most commonly adopted approaches. However, estimates reported in the literature often rely on different photometric datasets, stellar population synthesis models, star formation histories, and prior assumptions, potentially introducing systematic differences in the inferred host-galaxy properties. To mitigate these methodological differences, we perform uniform SED fitting of the multiband photometry of the FRB host galaxies in our sample, enabling more consistent comparisons of their stellar masses and SFRs.

The photometric data used in this analysis include the Dark Energy Spectroscopic Instrument (DESI) Legacy Imaging Surveys \citep{2016arXiv161100036D,2019AJ....157..168D} and its value-added catalog \citep{2019ApJS..242....8Z,2010AJ....140.1868W_Wise}, the Panoramic Survey Telescope and Rapid Response System (Pan-STARRS) survey \citep{2016arXiv161205560C_panstar}, the Sloan Digital Sky Survey (SDSS) \citep{2000AJ....120.1579Y_SDSS}, the UKIRT Infrared Deep Sky Survey (UKIDSS) \citep{2007MNRAS.379.1599L_UKIDSS} and the Galaxy Evolution Explorer
(GALEX) \citep{2005ApJ...619L...1M_GALEX}. All the data have been standardized to the AB magnitude system.

We use \texttt{Prospector} \citep{2021ApJS..254...22J_prospector} to perform SED fitting on the photometric data of our host-galaxy sample, including GALEX (FUV and NUV), SDSS (\texttt{u,g,r,i,z}-band composite model magnitudes), DESI and its value-added catalog (g,r,z,w1,w2), Pan-STARRS (g,r,i,z,y) and UKIDSS (y,j,h,k). When a host galaxy is covered by multiple optical surveys, we prioritize photometry from the deepest survey following the hierarchy DESI $>$ Pan-STARRS $>$ SDSS. In our SED fitting, model spectra are generated using the Flexible Stellar Population Synthesis code (FSPS) \citep{2009ApJ...699..486C_FSPS,2010ApJ...712..833C_FSPS2} through the \texttt{CSPSpecBasis} interface in \texttt{Prospector}. We adopt a parametric star formation history (SFH) with a delayed-$\tau$ form, $\mathrm{SFR}(t)\propto t\exp(-t/\tau)$ for $0\leq t\leq t_{\rm age}$. The redshift of each host galaxy is fixed to its observed value. We use the Chabrier initial mass function \citep{2003PASP..115..763C_IMF} and allow the stellar mass, stellar metallicity, galaxy age, star formation timescale, and dust attenuation to vary during the fitting. 

\begin{figure}
    \centering
    \includegraphics[width=0.95\columnwidth]{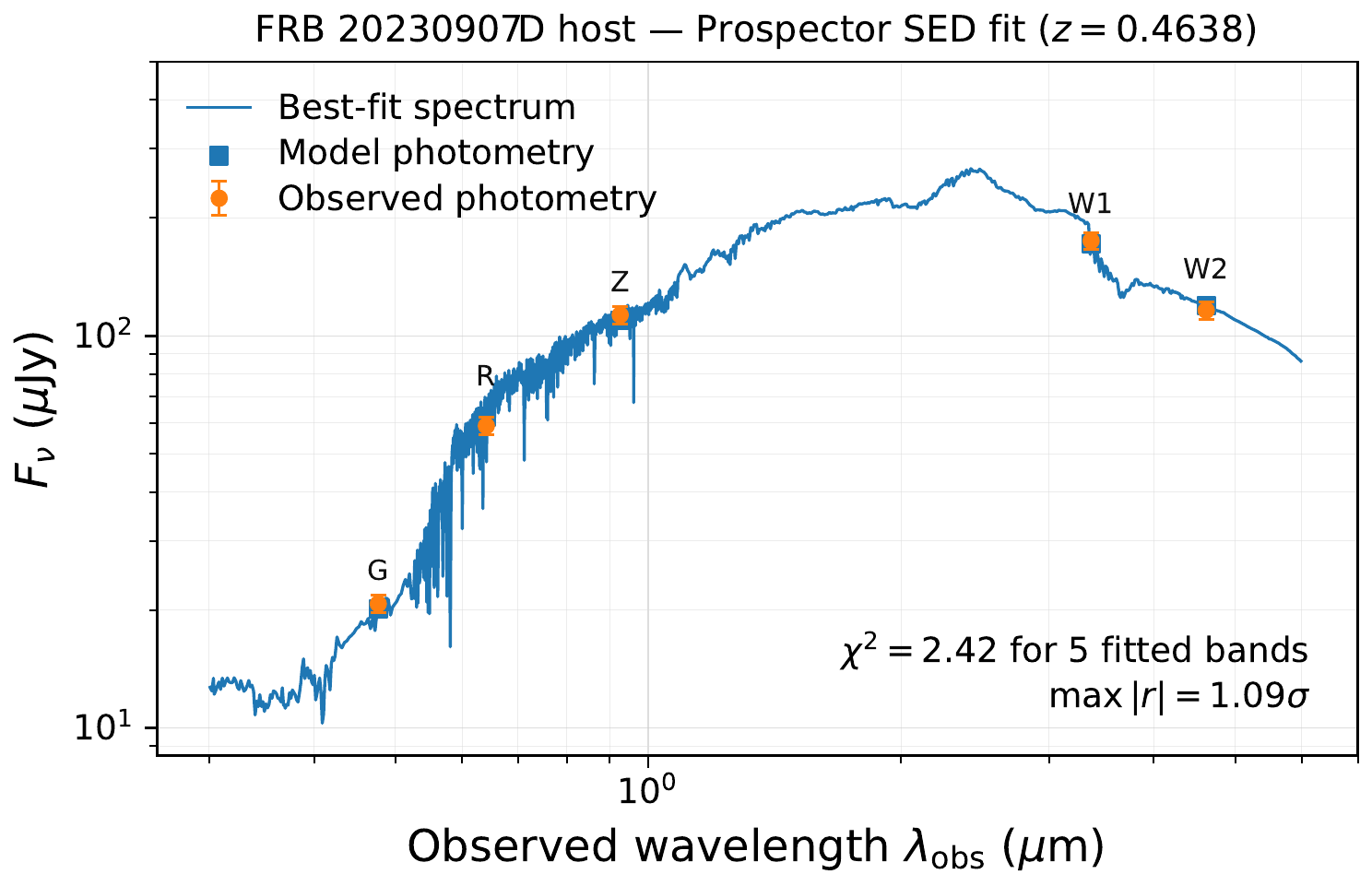}
    \caption{
    Example of \texttt{Prospector} SED fitting for the host galaxy of
    FRB 20230907D at $z=0.4638$. Orange circles with error bars show the observed flux densities ($F_\nu$ in $\mu\mathrm{Jy}$) in the five fitted photometric bands, while blue squares mark the corresponding model photometry and the solid blue curve shows the best-fit spectrum from \texttt{Prospector} using dynesty nested sampling.
    }
    \label{fig:sed_example}
\end{figure}

Because broad-band photometry alone places limited constraints on stellar metallicity, we follow \citet{2024Natur.635...61S_jinshuxianyan} and impose an informative stellar mass--metallicity prior based on \citet{2005MNRAS.362...41G_05mass-metal} to regularize the metallicity estimates. Dust attenuation is modeled using the \texttt{FSPS} \texttt{dust\_type=2} prescription, corresponding to a \citet{2001PASP..113.1449C} attenuation curve, and infrared dust re-emission is incorporated via the \citet{2007ApJ...657..810D_dustemission} template library. The posterior probability distributions are sampled using the dynamic nested sampling package \texttt{dynesty} \citep{2020MNRAS.493.3132S_dynesty}. As an illustration of our modeling pipeline, Figure~\ref{fig:sed_example} displays the best-fit SED for the host galaxy of FRB~20230907D ($z=0.4638$), demonstrating that the model photometry closely reproduces the observed fluxes across the optical and infrared bands. Across all 69 host galaxies in our sample, the median best-fit $\chi^2$ is 1.669 and the median standardized residual is 0.564.

\subsection{Host-galaxy Properties} 
\label{sec:jieguo}
From the resulting \texttt{Prospector} posterior distributions, we derive the surviving stellar mass ($M_\star$), instantaneous SFR, and specific star formation rate ($\mathrm{sSFR} \equiv \mathrm{SFR}/M_\star$) for each of the 69 FRB host galaxies. The stellar mass reported throughout this work corresponds to the current surviving stellar mass, obtained by multiplying the total formed stellar mass by the surviving mass fraction predicted by \texttt{FSPS}. For each posterior draw, the instantaneous SFR is evaluated analytically from the delayed-\(\tau\) SFH at $t = t_{\rm age}$. We report the posterior median as the fiducial estimate for each parameter, with the 16th--84th percentile range defining the $1\sigma$ uncertainty interval.

The 69 FRB host galaxies and their derived properties are summarized in the Appendix. Figure \ref{fig:general} shows their distribution in the stellar mass–SFR plane, together with the host-galaxy sample compiled in \citealt{2025arXiv250701270L}. The grayscale background represents low-redshift galaxies from the GSWLC-X2 catalog \citep{2016ApJS..227....2S_GSWLC,2018ApJ...859...11S_GSWLC}, which covers \(0.01<z<0.30\) and serves as a qualitative reference rather than a redshift-matched control sample. Our hosts span a broad range of stellar masses and SFRs. Adopting \(\mathrm{sSFR}=\mathrm{SFR}/M_\star<10^{-11}\,\mathrm{yr}^{-1}\) to identify quiescent galaxies \citep{2012MNRAS.424..232W}, we classify 58 hosts as star-forming and 11 as quiescent. Most hosts occupy the star-forming locus, while a smaller subset extends into the low-sSFR region, indicating that the observed sample includes both actively star-forming and quiescent environments.

Figure \ref{fig:general} also provides a visual comparison with the host-galaxy properties reported in \citealt{2025arXiv250701270L}, while a quantitative comparison for hosts common to the two studies is presented in the Appendix. Our stellar-mass estimates generally agree with the published values, whereas the SFR estimates show larger scatter and substantial differences for some individual hosts. These differences may arise from the adopted star-formation histories, photometric data and their treatment, and the definitions and timescales of the SFR estimates. Such systematic differences can shift the inferred positions of host galaxies in the stellar mass–SFR plane and consequently affect subsequent comparisons of FRB occurrence-rate models based on the maximum mean discrepancy (MMD). We discuss these limitations and possible improvements in Section \ref{sec:limitation}.

The uniformly derived stellar masses and SFRs therefore provide the observational reference for our subsequent population analysis. However, the distribution of the FRB hosts in the stellar mass--SFR plane alone does not determine whether the FRB occurrence rate intrinsically traces star formation, accumulated stellar mass, or star formation with a finite evolutionary delay. In the following section, we construct mock comparison samples based on the IllustrisTNG galaxy simulation, apply dust attenuation and optical selection cuts, and compare the observed stellar-mass distribution with those predicted by pure-SFR, pure-stellar-mass, mixed, and finite-delay occurrence-rate models.

\begin{figure*}[ht!]
\plotone{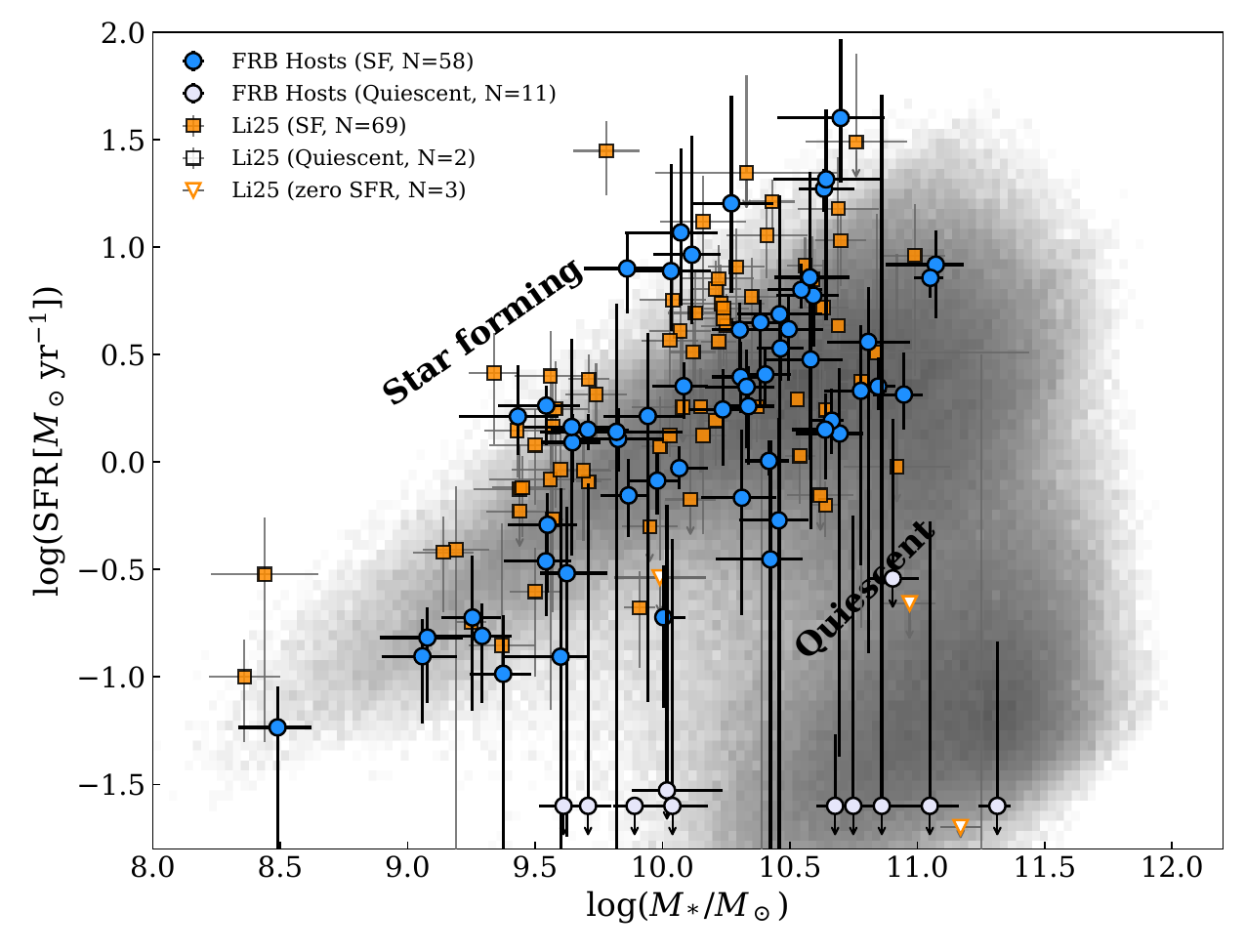}
\caption{Distribution of observed FRB host galaxies in the stellar mass--SFR plane. Blue filled and pale open circles represent the 58 star-forming and 11 quiescent hosts in our sample, respectively. Orange filled and open squares show the corresponding populations from the sample compiled by \citet{2025arXiv250701270L}. Open downward triangles mark hosts reported with zero SFR in that catalog, while short downward arrows indicate lower uncertainty bounds that extend to non-positive SFRs and therefore cannot be shown on the logarithmic axis. The grayscale background shows the distribution of low-redshift galaxies from the GSWLC-X2 catalog \citep{2016ApJS..227....2S_GSWLC,2018ApJ...859...11S_GSWLC}, for qualitative comparison. We classify hosts in our sample as quiescent if $\mathrm{sSFR}<10^{-11}\,\mathrm{yr}^{-1}$. For quiescent hosts with $\log(\mathrm{SFR})\leq-1.6$, we plot the SFR at $\log(\mathrm{SFR})=-1.6$ and use short downward arrows to indicate the lower limits; the upper ends of the error bars mark the corresponding 95th-percentile values. Error bars are omitted when the 95th-percentile value also lies below $-1.6$.
\label{fig:general}}
\end{figure*}

\section{Modeling FRB Host-Galaxy Stellar Mass Distributions with TNG100} \label{sec:tng_weighting}

Cosmological hydrodynamical simulations provide a powerful framework for modeling the formation and evolution of galaxy populations. IllustrisTNG \citep{2018MNRAS.473.4077P_TNG100,2018MNRAS.475..676S_TNG100,2018MNRAS.475..624N_TNG100,2018MNRAS.477.1206N_TNG100,2018MNRAS.480.5113M_TNG100,2019ComAC...6....2N_TNG} is a suite of large-volume cosmological magnetohydrodynamical simulations performed with the moving-mesh code \texttt{AREPO}, which follows the coupled evolution of dark matter, gas, stars, and supermassive black holes and can replicate many statistical properties of the observed galaxy populations. In this study, we utilize the TNG100-1 simulation, which offers an optimal balance between cosmological volume and baryonic mass resolution, providing a statistically large galaxy catalog over $0 \leq z \leq 0.7$ with well-resolved stellar masses, instantaneous SFRs, particle-level SFHs, and synthetic broad-band photometry.

\subsection{Galaxy Sample from TNG100}
We select a galaxy sample from snapshots 99, 96, 94, 91, 84, 78, 72, 67, and 59 of TNG100-1, corresponding to redshifts of 0.0, 0.03, 0.06, 0.1, 0.2, 0.3, 0.4, 0.5, and 0.7. For each snapshot, we extracted the group-catalog fields
\texttt{SubhaloMassType}, \texttt{SubhaloSFR},
\texttt{SubhaloStellarPhotometrics}, \texttt{SubhaloLenType},
and \texttt{SubhaloFlag}. The surviving stellar mass was taken from the stellar component of \texttt{SubhaloMassType}

\begin{equation}
    M_\star = \texttt{SubhaloMassType[:,4]}\times 10^{10}/h \cdot M_\odot
\end{equation}

while the instantaneous SFR is taken directly from \texttt{SubhaloSFR}, which represents the sum of the individual SFRs of all gas cells gravitationally bound to the subhalo. Similarly, \texttt{SubhaloLenType[:,4]} records the number of bound stellar particles.

To ensure a clean sample of well-resolved cosmological galaxies, we retain only subhalos with positive finite stellar mass, finite non-negative SFR, \texttt{SubhaloFlag} $= 1$ (which excludes non-cosmological baryonic fragments or disk substructures), and at least 20 bound stellar particles ($N_\star = \texttt{SubhaloLenType[:,4]} \ge 20$), as subhalos with fewer stellar particles lack reliable particle-level SFHs. Because no additional fixed stellar-mass threshold is imposed, the effective lower mass limit is set by the 20-particle criterion, corresponding to a minimum stellar mass of $1.24 \times 10^7\,M_\odot$ across the analyzed snapshots. We include both central and satellite subhalos that satisfy these quality cuts.

\subsection{Reconstruction of Star Formation Histories of TNG100 galaxies}
\label{sec:tng_sfh}

Evaluating the finite-delay progenitor model requires an estimate of the past star formation associated with each candidate host galaxy. We reconstructed the SFH of each selected TNG100 galaxy from the stellar particles bound to its \texttt{SUBFIND} subhalo. For every stellar particle, we extracted \texttt{GFM\_StellarFormationTime} and \texttt{GFM\_InitialMass}, corresponding to the formation scale factor \(a_{{\rm form},p}\) and the initial mass \(M_{{\rm init},p}\). We excluded wind-phase particles with \(a_{{\rm form},p}\leq0\) and particles with non-positive initial masses. The formation scale factor was converted to a formation time using the cosmological parameters of TNG100. For a galaxy observed at cosmic time \(t_{\rm snap}\), the lookback time to the formation of particle \(p\) is
\begin{equation}
\tau_p = t_{\rm snap}-t_{{\rm form},p},
\end{equation}
and only particles with \(0\leq\tau_p\leq t_{\rm snap}\) were retained.

We binned the particles by lookback time, using a 0--1 Myr bin for very recent star formation and logarithmically spaced bins from 1 Myr up to the cosmic age of the snapshot (maximum 14 Gyr). For each bin \(j\), the total formed stellar mass and the mean SFR are
\begin{equation}
\Delta M_{{\rm formed},j} = \sum_{p\in j} M_{{\rm init},p},
\qquad
{\rm SFR}_j = \frac{\Delta M_{{\rm formed},j}}{\Delta t_j},
\end{equation}
where \(\Delta t_j\) is the bin width.

% Using \texttt{GFM\_InitialMass} ensures that the reconstructed SFH traces the mass originally formed, whereas the current stellar mass from \texttt{SubhaloMassType} represents the surviving bound mass. The resulting SFH is a fossil record of the present stellar population, including in-situ and accreted stars, rather than the instantaneous SFR history of the main progenitor. This reconstructed SFH is used below to calculate the FRB occurrence rate for the finite-delay progenitor model.
We use \texttt{GFM\_InitialMass} to account for stellar mass loss since formation. The reconstructed SFH includes both in-situ and accreted stars currently bound to the subhalo and therefore differs from the SFH of its main progenitor. This SFH is then used to calculate the FRB occurrence rate in the finite-delay model.

\subsection{Dust Attenuation and Optical Selection of TNG100 Galaxies}
\label{subsec:dust}

The observed sample of FRB host galaxies may not be representative of the intrinsic host-galaxy population. In addition to selection effects associated with the radio detection of FRBs, the identification and characterization of host galaxies are also influenced by their optical detectability. Dust attenuation within host galaxies and the finite depth of optical imaging can therefore bias the observed stellar-mass and SFR distributions. To approximately account for these optical effects, we applied a simplified dust-attenuation prescription and an $r$-band magnitude limit to the TNG100 galaxy samples.

We estimated the internal attenuation using the stellar-mass-dependent relation for nebular H$\alpha$ attenuation derived by \citet{2010MNRAS.409..421G_xiaoguang}:

\begin{equation}
A_{\mathrm{H}\alpha}
=
0.91 + 0.77X + 0.11X^2 - 0.09X^3,
\end{equation}

where

\begin{equation}
X =
\log_{10}\left(\frac{M_\star}{10^{10}M_\odot}\right).
\end{equation}

Since this relation describes nebular-line attenuation rather than stellar-continuum attenuation, we converted $A_{\mathrm{H}\alpha}$ to an approximate stellar-continuum attenuation
in the SDSS $r$ band. Specifically, we adopted
$A_{6563,\mathrm{cont}}=0.76A_{\mathrm{H}\alpha}$ and then rescaled this value from 6563\,\AA\ to the effective wavelength of the SDSS $r$ band using the Calzetti attenuation law. This yields

\begin{equation}
A_r \simeq 0.805\,A_{\mathrm{H}\alpha}.
\end{equation}

The Garn \& Best relation was calibrated for star-forming galaxies over a limited stellar-mass range. In the implementation used here, the stellar mass
entering the attenuation relation was therefore restricted to $8.5 \leq \log_{10}(M_\star/M_\odot) \leq 11.5$, avoiding extrapolation of
the polynomial beyond its calibration range. The attenuation was applied
to galaxies with ${\rm SFR}>0.01\,M_\odot\,{\rm yr}^{-1}$, while galaxies below this threshold were assigned $A_r=0$.

%, an event redshift was drawn within the redshift shell represented by its parent TNG100 snapshot
The redshift of each galaxy is determined by the snapshot it belongs to. The luminosity distance was then calculated at this event redshift. We also applied an $r$-band
$K$-correction given by \cite{2023ApJ...951..137K_Kr},

\begin{equation}
K_r =
\left[
13.3(g-r)_{\rm rest}
-0.5
-3.5(z-1.47)^2
\right]
\log_{10}(1+z),
\end{equation}

where $(g-r)_{\rm rest}$ is the rest-frame color of the TNG100 galaxy.
The apparent $r$-band magnitude was then calculated as

\begin{equation}
m_r =
M_r
+
5\log_{10}\left(\frac{D_L}{10\,{\rm pc}}\right)
+
K_r
+
A_r ,
\end{equation}

where $M_r$ is the intrinsic rest-frame absolute magnitude and $D_L$ is the
luminosity distance at the mock FRB event redshift.

Finally, we retained only galaxies satisfying

\begin{equation}
m_r \leq 23.5.
\end{equation}

This magnitude limit is intended as a simplified approximation to the optical
detectability of FRB host galaxies rather than the selection function of any
specific imaging survey. The limitations of this simplified treatment are
discussed in Section~\ref{sec:discussion}.

\subsection{FRB Progenitor Models and Their Occurrence-Rate Prescriptions} \label{subsec:occur}
We evaluate four physically motivated prescriptions for assigning FRB occurrence rates to TNG100 galaxies. For a given candidate galaxy pool, the raw occurrence rate $R_{{\rm FRB},i}$ of the $i$-th galaxy under a specific progenitor model is converted into a normalized probability weight,
\begin{equation}
    w_i = \frac{R_{{\rm FRB},i}}{\sum_j R_{{\rm FRB},j}},
\end{equation}
where $w_i$ represents the relative probability that the $i$-th galaxy hosts an FRB. In the one-dimensional analysis of Section~\ref{subsec:cdf}, the normalization sum $\sum_j$ is evaluated globally across the pooled sample of all nine TNG100 snapshots.
 
One of the models, the SFR-tracing population model, assumes that the FRB occurrence rate is proportional to the current instantaneous SFR of the host galaxy. Galaxies with higher SFRs therefore receive larger weights. For the \(i\)-th galaxy, the FRB occurrence rate under this prescription is given by
\begin{equation}
    R_{{\rm FRB},i}^{\rm SFR}
    \propto
    {\rm SFR}_i,
\end{equation}
where \({\rm SFR}_i\) denotes the instantaneous SFR of the \(i\)-th galaxy. This prescription represents a limiting case in which the FRB progenitor population is closely associated with very recent star formation and corresponds approximately to a negligible delay between star formation and FRB production.

We also consider an alternative limiting population model, the stellar mass-tracing population model, which assumes that the FRB occurrence rate traces the accumulated stellar population and is proportional to the surviving stellar mass:
\begin{equation}
R_{{\rm FRB},i}^{M_\star}
\propto M_{\star,i},
\end{equation}
where \(M_{\star,i}\) represents the current mass of surviving stars in the \(i\)-th galaxy. More massive galaxies receive greater weights, irrespective of their current star-formation activity, as the weighting depends solely on surviving stellar mass.

In addition to these two limiting prescriptions, we consider a two-component mixed model motivated by \citet{2025ApJS..277...43M}, who inferred an SFR-tracing fraction of approximately $0.58$ (and a corresponding stellar-mass-tracing fraction of $f_{M_\star} = 0.42$) by modeling the dispersion-measure and scattering-time distributions of CHIME/FRB events. We construct this fixed-mixture benchmark by linearly combining the separately normalized SFR-tracing and stellar-mass-tracing weights:
\begin{equation}
R_{{\rm FRB},i}^{\rm mix}
\propto
\left[1-f_{M_\star}\right]
\frac{{\rm SFR}_{i}}{\sum_{j}{\rm SFR}_{j}}
+
f_{M_\star}
\frac{M_{\star,i}}{\sum_{j}M_{\star,j}},
\label{eq:mixed_host_weight}
\end{equation}
where $f_{M_\star} = 0.42$ denotes the global stellar-mass-tracing fraction. However, depending on the different redshift intervals, the actual tracking proportion will be adjusted. The fraction 0.42 refers to the overall tracking proportion of the galaxy.

To explicitly account for a possible delay between star formation and FRB production, we further consider a finite-delay population model based on a delay-time distribution (DTD). This model links the FRB occurrence rate to the galaxy's past star formation history rather than its instantaneous SFR. We employ a delayed-exponential form for the DTD:
\begin{equation}
\Psi(\Delta t\mid\tau_{\rm d})
=
\frac{\Delta t}{\tau_{\rm d}^{2}}
\exp\left(-\frac{\Delta t}{\tau_{\rm d}}\right),
\qquad
\Delta t\geq0,
\end{equation}
where \(\Delta t\) is the time between star formation and an FRB event, and $\tau_{\rm d}$ represents the characteristic delay timescale. This distribution peaks at $\Delta t=\tau_{\rm d}$ and has a mean delay time of $2\tau_{\rm d}$.

In this delayed population model, the FRB occurrence rate in the i-th galaxy is proportional to the convolution of its reconstructed SFH with the DTD:
\begin{equation}
R_{{\rm FRB},i}^{\rm DTD}(t)
\propto
\int_0^t
{\rm SFR}_i(t-\Delta t)
\Psi(\Delta t\mid\tau_{\rm d})
\,{\rm d}\Delta t,
\end{equation}
% where \(\rm SFR_i(t-\Delta t)\) is the galaxy's past star-formation rate. Each epoch is weighted by the DTD according to its delay time, with the weight peaking at $\Delta t=\tau_{\rm d}$. Integrating over the entire SFH yields the galaxy's relative FRB occurrence rate at the current snapshot.
where \(t\) is the cosmic time of the snapshot and \({\rm SFR}_i(t-\Delta t)\) is the star-formation rate at time \(t-\Delta t\). The contribution from each star-formation epoch is weighted by the DTD, which peaks at $\Delta t=\tau_{\rm d}$ for the adopted delayed-exponential form. The integral therefore yields the galaxy's relative FRB occurrence rate at the snapshot time.

\subsection{Comparison of Predicted and Observed FRB Host Stellar Mass Distributions}
\label{subsec:cdf}

After assigning FRB occurrence-rate weights to TNG100 galaxies under different population models, we compare their predicted stellar-mass distributions with those of the observed FRB hosts. For the observed sample, we use the surviving stellar masses inferred from the \texttt{Prospector} fitting. For the simulated galaxy sample, comprising TNG100-1 galaxies that satisfy the stellar-particle, galaxy-quality, dust-attenuation, and optical-selection criteria described above, we use their stellar masses at the corresponding simulation snapshot. 

For TNG100 galaxies with stellar masses \(M_{\star,i}\) and FRB occurrence-rate weights \(w_i\), the weighted stellar-mass cumulative distribution function (CDF) is given by

\begin{equation}
F_{\rm model}(M_\star) =
\frac{
\displaystyle \sum_i
w_i\,\mathcal{H}\!\left(M_\star-M_{\star,i}\right)
}{
\displaystyle \sum_i w_i
},
\end{equation}

where \(\mathcal{H}\) is the Heaviside step function. We evaluate the weighted CDF using all simulated galaxies that satisfy the criteria described above, thereby capturing the stellar-mass distribution implied by each FRB occurrence-rate prescription without the sampling fluctuations associated with a finite Monte Carlo realization.

\begin{figure*}[ht!]
    \plotone{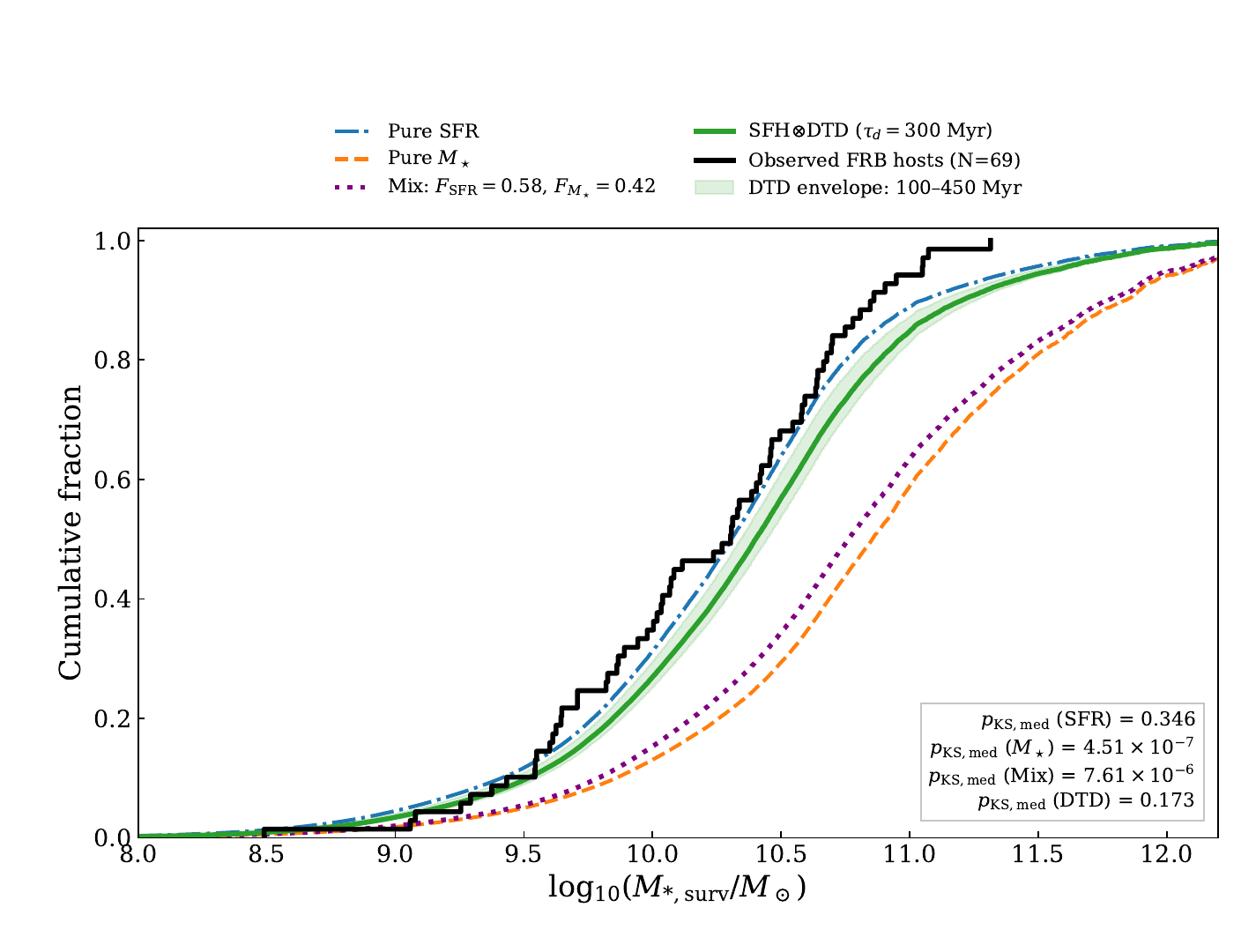}
    \caption{
    Stellar-mass cumulative distribution functions of the observed FRB host
    galaxies and the TNG100 galaxy population under different FRB
    occurrence-rate prescriptions. The black step curve shows the observed CDF constructed from the posterior median surviving stellar masses of the 69 FRB hosts. The model CDFs are weighted by the corresponding FRB occurrence rates. The blue dash-dotted and orange dashed curves show models in which the rate is proportional to the instantaneous star formation rate (SFR) and stellar mass, respectively. The purple dotted curve shows the mixed model, using mixture of 58\% SFR and 42\% stellar mass. The solid green curve shows the finite-delay model, in which each galaxy’s star formation history is convolved with a delayed-exponential delay-time distribution with \(\tau_d=300\) Myr. The green shaded band spans the model CDFs obtained for \(\tau_d=100\)–450 Myr. 
    }
    \label{figure:CDF}
\end{figure*}

For the observed FRB hosts, we use the standard empirical CDF without additional occurrence-rate weighting, given as

\begin{equation}
F_{\rm obs}(M_\star)
=
\frac{1}{N_{\rm obs}}
\sum_{n=1}^{N_{\rm obs}}
\mathcal{H}\!\left(M_\star-M_{\star,n}\right),
\end{equation}

where $M_{\star,n}$ is the posterior median stellar mass of the \(n\)-th host. Figure~\ref{figure:CDF} compares the observed host stellar-mass CDF with those predicted by TNG100 under different FRB population models.

To quantify the agreement between each progenitor model and the observed sample, we performed two-sample Kolmogorov–Smirnov (KS) tests using Monte Carlo realizations. For each realization, we randomly drew \(N_{\rm obs}\) simulated host galaxies according to the normalized weights \(w_i/\sum_i w_i\), matching the observed sample size, and calculated the KS statistic \(D_{\rm KS}\) and corresponding \(p\)-value \(p_{\rm KS}\).

The one-dimensional stellar-mass CDF comparison indicates that the pure-SFR prescription most closely reproduces the observed FRB host stellar-mass distribution. By contrast, both the pure stellar-mass and mixed ($f_{M_\star} = 0.42$) models systematically overpredict the fraction of high-mass hosts, yielding poor agreement with median KS test \(p\)-values of $p_{\rm KS} < 0.05$. Meanwhile, the finite-delay model ($\tau_{\rm d} = 300\text{ Myr}$) remains statistically consistent with the observed stellar-mass distribution and cannot be ruled out by the one-dimensional test alone.

This one-dimensional comparison provides an initial constraint on FRB occurrence-rate prescriptions but has two key limitations. First, it does not account for radio-detection selection effects. Second, reducing the host population to stellar mass alone discards the joint information in the \(M_\star\)--SFR plane. Consequently, different prescriptions may yield similar stellar-mass CDFs while predicting distinct two-dimensional host distributions.

In the following section, we address these limitations through a full forward-modeling framework. We assign FRB events to TNG100 galaxies under different occurrence-rate prescriptions, apply radio selection using \texttt{frbpoppy}, and then impose the optical-selection criteria described above. We compare the resulting mock host population with the observed FRB hosts in the two-dimensional \(M_\star\)--SFR plane.

\section{Forward Modeling of the Observable FRB Host Population with
\texttt{frbpoppy}}
\label{sec:frbpoppy}

We construct observable mock FRB host samples through a two-stage procedure: building survey-selected parent pools and drawing mock realizations from those pools. We first divide the redshift range into three intervals, \(0\leq z\leq0.2\), \(0.2<z\leq0.4\), and \(0.4<z\leq0.7\), and generate \(10^5\) mock intrinsic FRB events within each interval. Each event is assigned to a TNG100 snapshot according to its sampled redshift, and a host galaxy is drawn from that TNG100 snapshots with a probability proportional to the adopted FRB occurrence rate. The resulting event–host pairs are then evaluated separately under the CHIME, ASKAP, and DSA-110 radio-selection functions, followed by the optical host-detection cut. Finally, we draw approximately equal numbers of observable mock events from the three survey-selected pools in each redshift interval. The resulting realizations contain 37, 23, and 9 events in the three intervals, respectively, for a total of 69 mock FRBs and their host galaxies. We generate multiple independent realizations of these 69-event samples to enable statistical analysis.

This redshift-stratified approach is adopted to reduce the influence of differences between the redshift distributions of the observed and simulated samples. Both the stellar mass and SFR distributions of galaxies evolve with redshift, while radio-detection and optical host-identification probabilities are also redshift dependent. By matching the number of observed hosts in each redshift interval, we reduce the possibility that differences in redshift composition are mistaken for discrepancies in the FRB occurrence-rate prescriptions. Our analysis therefore focuses on reproducing the host-galaxy properties conditional on the observed redshift composition, rather than predicting the intrinsic FRB redshift distribution or absolute event rate.

Within each redshift bin, we first generate intrinsic mock FRB events with redshifts drawn from a constant comoving volume density distribution (\texttt{vol\_co}) in \texttt{frbpoppy}, and map each event to the corresponding TNG100 snapshot. A host galaxy is then assigned from that snapshot according to the adopted occurrence-rate prescription. We pass each mock event through the radio-selection functions of CHIME, ASKAP, and DSA-110 implemented in \texttt{frbpoppy}, followed by the optical host-detection criterion described in Section~\ref{subsec:dust}, to determine whether the event would be observable and its host identifiable. The selected events are retained in separate pools for each occurrence-rate model, redshift interval, and survey. These pools are subsequently used to draw repeated mock realizations with the same total sample size and redshift-bin counts as the observed sample. Mock events in all three bins form one realization for comparison with the observed sample. This framework enables a direct comparison with observations while accounting for the assumed FRB occurrence rates and both radio and optical selection effects. The following subsections describe the individual steps in detail.

\subsection{FRB Population-synthesis Framework with \texttt{frbpoppy}}
\label{sec:four}

We model radio-selection effects using the \texttt{frbpoppy} population-synthesis framework
\citep{2019A&A...632A.125G_frbpoppy}. This package generates intrinsic properties for mock FRB events and propagates the simulated population through survey-specific
selection functions. Unless otherwise specified below, we retain the default \texttt{frbpoppy} prescriptions.

We generate intrinsic event redshifts within each of the three redshift intervals using the constant comoving volume density prescription (\texttt{vol\_co}) in \texttt{frbpoppy}. Host galaxies are then assigned to these events based on their generated redshifts using the procedure described in Section~\ref{sec:allocate}. Cosmological distances and all redshift-dependent quantities are evaluated consistently at the generated event redshifts.

%. Each TNG100 snapshot was assigned a redshift interval bounded by the midpoints between adjacent snapshots. After assigning a mock FRB to a host galaxy, we drew the event redshift continuously within the corresponding interval, weighted by the effective differential comoving-volume distribution,}

%\begin{equation}
%p(z)\propto
%\frac{1}{1+z}\frac{{\rm d}V_{\rm c}}{{\rm d}z},
%\end{equation}

%where the factor $(1+z)^{-1}$ accounts for cosmological time dilation. We then

Because individual sky coordinates were not assigned to mock FRB bursts, we did not calculate line-of-sight-dependent Milky Way dispersion measures using the Galactic electron-density model of \citet{2002astro.ph..7156C_DM}. Instead, we adopted a fixed Galactic contribution of

\begin{equation}
{\rm DM}_{\rm MW}=30~{\rm pc~cm^{-3}}.
\end{equation}

The intergalactic DM contribution was approximated as

\begin{equation}
{\rm DM}_{\rm IGM}=1000z~{\rm pc~cm^{-3}},
\end{equation}

and the total observed dispersion measure was calculated as

\begin{equation}
{\rm DM}_{\rm obs}
=
{\rm DM}_{\rm MW}
+
{\rm DM}_{\rm IGM}
+
\frac{{\rm DM}_{\rm host}}{1+z}.
\end{equation}

Following \citet{2022ApJ...931...88C_DMhost}, the rest-frame host-galaxy
dispersion measure was drawn from a log-normal distribution,

\begin{equation}
\log_{10}
\left(
\frac{{\rm DM}_{\rm host}}{{\rm pc~cm^{-3}}}
\right)
\sim
\mathcal{N}
\left[
\log_{10}(166),\,0.35^2
\right].
\end{equation}

For numerical stability, the sampled values were restricted to
$20 \leq {\rm DM}_{\rm host} \leq 2000~{\rm pc~cm^{-3}}$.

The host-galaxy scattering time was calculated as (\citealt{2022ApJ...931...88C_DMhost})

\begin{equation}
t_{\rm scat}
=
0.48\,A_{\rm FG}
\left(
\frac{{\rm DM}_{\rm host}}
{100~{\rm pc~cm^{-3}}}
\right)^2
\nu_{\rm obs}^{-4}
(1+z)^{-3}\text{ ms},
\end{equation}

where $\nu_{\rm obs}$ is the observing frequency in GHz and $A_{\rm FG}$ describes variations in the strength of turbulent scattering. We drew $A_{\rm FG}$ from a log-normal distribution with median unity and a
dispersion of 0.76 dex, restricting the sampled values to
$10^{-3}\leq A_{\rm FG}\leq10^2$ \citep{2025A&A...693A.279P}.

We model the CHIME and ASKAP fly's-eye survey configurations using the corresponding survey models in \texttt{frbpoppy}. We also implement an approximate DSA-110 commissioning configuration based on the instrumental characteristics reported by \citet{2024ApJ...967...29L}. The observing frequencies adopted for the scattering calculations are 0.6, 1.4, and 1.405 GHz for CHIME, ASKAP, and DSA-110, respectively. \citet{2024ApJ...967...29L} noted that the observing efficiency during DSA-110 commissioning was insufficiently characterized to estimate an FRB event rate. We therefore use our simplified DSA-110 configuration as a first-order model of radio-selection effects, rather than as a calibrated completeness function or a predictor of absolute event rates. After applying the survey selection criteria, we additionally required

\begin{equation}
t_{\rm scat}\leq100~{\rm ms},
\end{equation}

to remove events whose scattering broadening exceeds the adopted maximum search width.

\subsection{Mock FRB-event Allocation and Survey Selection}
\label{sec:allocate}

As in Section~\ref{subsec:occur}, we evaluate four FRB progenitor prescriptions: the pure-SFR, pure stellar-mass, mixed ($f_{M_\star} = 0.42$), and finite-delay models. For each model, we generate multiple composite realizations of 69 observable events stratified across our three fiducial redshift bins: 37 events at $0 \leq z \leq 0.2$, 23 at $0.2 < z \leq 0.4$, and 9 at $0.4 < z \leq 0.7$. Within each redshift bin, we initialize $10^5$ intrinsic mock bursts in \texttt{frbpoppy} with redshifts drawn from the \texttt{vol\_co} distribution, which weights events proportionally to the time-dilated differential comoving volume:
\begin{equation}
p(z) \propto \frac{1}{1+z}\frac{{\rm d}V_{\rm c}}{{\rm d}z}.
\end{equation}
To suppress Monte Carlo variance across different models, we use a common set of random number seeds when generating the intrinsic FRB properties and event redshifts, ensuring that all four progenitor prescriptions are evaluated on identical underlying burst realizations.

We consider galaxies from TNG100 snapshots 99, 96, 94, 91, 84, 78, 72, 67, and 59 as potential FRB hosts, corresponding approximately to redshifts \(z=0\), 0.03, 0.06, 0.1, 0.2, 0.3, 0.4, 0.5, and 0.7, respectively.  Each snapshot is assigned a redshift sub-shell bounded by the midpoints between the redshifts of adjacent snapshots. Because the comoving volume weighting within each redshift bin is already accounted for when drawing the event redshifts via the \texttt{vol\_co} prescription, each generated FRB at redshift $z$ is directly mapped to the TNG100 snapshot $s(z)$ whose sub-shell encloses $z$.

Within the matched snapshot $s(z)$, we assign every eligible galaxy $i \in \mathcal{G}_{s(z)}$ a non-negative FRB occurrence rate $R_i^{(m)}$ according to progenitor model $m$ (Section~\ref{subsec:occur}). For each mock FRB event at redshift $z$, a host galaxy is randomly drawn from $\mathcal{G}_{s(z)}$ according to the normalized occurrence-rate probability:
\begin{equation}
P(i \mid z, m) = \frac{R_i^{(m)}}{\displaystyle\sum_{j \in \mathcal{G}_{s(z)}} R_j^{(m)}}, \qquad i \in \mathcal{G}_{s(z)}.
\end{equation}
Host galaxies are drawn with replacement—meaning that a selected galaxy is returned to the candidate pool after each draw so that an individual TNG100 galaxy, particularly one with a high occurrence rate $R_i^{(m)}$, can host multiple simulated FRB events. Once a host galaxy is assigned, the burst's continuous redshift $z$ is used consistently to evaluate cosmological distances, dispersion measures, scattering timescales, and apparent optical magnitudes.

To model radio-detection selection effects, we passed the same mock FRB population separately through the \texttt{chime-frb} and \texttt{askap-fly} survey configurations provided by \texttt{frbpoppy} and the approximate \texttt{DSA-110} commissioning configuration implemented in this work, as described in Section \ref{sec:four}. We adopted characteristic observing frequencies of
0.6~GHz for CHIME \citep{2018ApJ...863...48C_chime} and 1.4~GHz for ASKAP
\citep{2018Natur.562..386S_askap} and DSA-110 \citep{2024ApJ...967...29L}, while retaining the default survey parameters provided by \texttt{frbpoppy} unless otherwise specified.

For each occurrence-rate model and redshift interval, the same intrinsic event–host pairs are evaluated separately under the CHIME, ASKAP, and DSA-110 survey configurations. Within each survey, events that pass the radio-detection criteria and the scattering-width cut are retained only if their assigned hosts also satisfy the optical magnitude limit, \(m_r\leq23.5\). This produces three survey-selected pools per redshift interval for each occurrence-rate model.

Finally, to construct mock realizations that match both the sample size ($N_{\rm obs} = 69$) and the multi-facility composition of our observed sample (which comprises comparable numbers of ASKAP, DSA, and CHIME localizations), we combine the optically and radio-selected mock hosts from CHIME, ASKAP, and DSA-110 in an approximately equal (1:1:1) ratio within each redshift bin. Specifically, each composite realization draws 37 events at $0 \leq z \leq 0.2$ (13, 12, and 12 from the three surveys), 23 events at $0.2 < z \leq 0.4$ (8, 8, and 7), and 9 events at $0.4 < z \leq 0.7$ (3 from each survey). These redshift-stratified mock realizations are then used for the two-dimensional distribution comparisons in Section~\ref{sec:mmd}.

\subsection{Two-dimensional Comparison between the Observed and Simulated Host Populations}
\label{sec:mmd}

To determine which FRB occurrence-rate prescription and corresponding progenitor model best reproduces the observed host-galaxy population after applying radio and optical selection criteria, we compared the observed and simulated host distributions in the two-dimensional stellar-mass--SFR plane using the maximum mean discrepancy (MMD)
\citep{Gretton2012_mmd}. For each FRB host, we define the two-dimensional vector

\begin{equation}
\mathbf{x}_i =
\left(
\log_{10}\frac{M_{\star,i}}{M_\odot},
\log_{10}\frac{{\rm SFR}_i}{M_\odot\,{\rm yr}^{-1}}
\right).
\end{equation}

The observed host sample is denoted by \(X\), and a mock observable host sample generated from a given occurrence-rate model is denoted by \(Y\).

For star-forming hosts, we adopted the posterior median SFR. For hosts classified as quiescent, for which the SFR is poorly constrained and is more appropriately regarded as an upper limit, we adopted the 95th-percentile posterior SFR as a representative value. Because broadband SED fitting has limited sensitivity to very low star-formation activity, using posterior medians for quiescent galaxies can yield artificially small SFR values that fall into the prior-dominated tail; such extreme logarithmic outliers would inflate the pooled SFR dispersion during $z$-score standardization and artificially broaden the median-distance RBF kernel bandwidth, thereby reducing the sensitivity of the MMD test to genuine differences among the main star-forming population. This treatment allows the quiescent hosts to be included in the two-dimensional comparison, but should not be interpreted as a formal censored-data MMD analysis.

Although both stellar mass and SFR are expressed logarithmically, their numerical dispersions remain different. To prevent either dimension from dominating the Euclidean distances entering the kernel, we standardized the two variables before calculating the MMD. For each observed--mock comparison, we formed the pooled sample

\begin{equation}
Z = X \cup Y,
\end{equation}

and calculated the pooled mean \(\mu_d\) and standard deviation \(\sigma_d\) for each dimension \(d\). Both samples were then transformed using

\begin{equation}
x'_{i,d}
=
\frac{x_{i,d}-\mu_d}{\sigma_d},
\qquad
y'_{j,d}
=
\frac{y_{j,d}-\mu_d}{\sigma_d}.
\end{equation}

The same transformation was therefore applied to the observed and mock samples within each comparison.

We used a Gaussian radial-basis-function (RBF) kernel,

\begin{equation}
k(\mathbf{x}',\mathbf{y}')
=
\exp\left[
-\gamma
\left\|
\mathbf{x}'-\mathbf{y}'
\right\|^2
\right].
\end{equation}

The kernel bandwidth was determined using the median-distance heuristic.
For the pooled standardized sample, we calculated all non-zero squared
pairwise distances and defined

\begin{equation}
d_{\rm med}^{\,2}
=
{\rm median}
\left\{
\left\|
\mathbf{z}'_a-\mathbf{z}'_b
\right\|^2
\right\}_{a\neq b}.
\end{equation}

The RBF parameter was then set to

\begin{equation}
\gamma
=
\frac{1}{2d_{\rm med}^{\,2}}.
\end{equation}

For two samples containing \(n\) and \(m\) objects, respectively, we used
the unbiased estimator of the squared MMD,

\begin{flalign}
& \widehat{\mathrm{MMD}}_u^2(X,Y) \notag \\
& = \frac{1}{n(n-1)}\sum_{i\neq j}^{n} k(\mathbf{x}'_i,\mathbf{x}'_j) \notag \\
& \quad + \frac{1}{m(m-1)}\sum_{i\neq j}^{m} k(\mathbf{y}'_i,\mathbf{y}'_j)
 - \frac{2}{nm}\sum_{i=1}^{n}\sum_{j=1}^{m} k(\mathbf{x}'_i,\mathbf{y}'_j).
\end{flalign}

Smaller estimated values generally indicate greater similarity between the two distributions. However, because the unbiased estimator is not guaranteed to be nonnegative, finite-sample fluctuations can yield negative estimates, particularly when the underlying distributions are similar.

\subsubsection{Repeated-sampling Model Check}

Since a single mock realization of 69 events is subject to finite-sample statistical fluctuations, we evaluate the model agreement over $N_{\rm rep} = 300$ Monte Carlo realizations. In each realization $r$, we construct a bootstrap sample of the observed hosts, $X_{\rm boot}^{(r)}$, by randomly drawing 69 hosts with replacement from the observed sample $X$. We also independently draw two mock samples, $Y_1^{(r)}$ and $Y_2^{(r)}$, each containing 69 hosts sampled without replacement from the much larger preselected pools of observable simulated hosts.

The mock sampling is stratified by both redshift and survey facility. Each realization comprises
\begin{equation}
N_z = 37 + 23 + 9 = 69,
\end{equation}
mock hosts across the $0 \leq z \leq 0.2$, $0.2 < z \leq 0.4$, and $0.4 < z \leq 0.7$ intervals, respectively. Within each redshift bin, the required events are drawn in an approximately equal (1:1:1) proportion from the pre-selected CHIME, ASKAP, and DSA-110 observable host pools. Concatenating the three redshift subsamples yields a composite mock realization that strives to match both the redshift distribution and the telescope composition of the observed sample. For each realization, we calculate

\begin{equation}
D_{\rm OM}^{2,(r)}
=
\widehat{{\rm MMD}}_u^2
\left(
X_{\rm boot}^{(r)},Y_1^{(r)}
\right),
\end{equation}

and

\begin{equation}
D_{\rm MM}^{2,(r)}
=
\widehat{{\rm MMD}}_u^2
\left(
Y_1^{(r)},Y_2^{(r)}
\right).
\end{equation}

The distribution of \(D_{\rm MM}^2\) characterizes the finite-sample fluctuations expected when two independent samples are drawn from the same simulated galaxy population. We therefore use the 95th percentile of this distribution as an empirical reference threshold for model-internal fluctuations.

We define the reject fraction as

\begin{equation}
f_{\rm reject}
=
\frac{1}{N_{\rm rep}}
\sum_{r=1}^{N_{\rm rep}}
\mathcal{I}
\left[
D_{\rm OM}^{2,(r)}
>
Q_{0.95}\left(D_{\rm MM}^2\right)
\right],
\end{equation}

where $N_{\rm rep}=300$, $\mathcal{I}$ is the indicator function, and $Q_{0.95}$ denotes the 95th percentile of the mock--mock discrepancy distribution.
A larger $f_{\rm reject}$ indicates that the observed--mock discrepancy more frequently exceeds the level of finite-sample fluctuations expected within the model, suggesting poorer agreement between the observed and simulated host populations. We emphasize that $f_{\rm reject}$ is an empirical model-check diagnostic rather than a formal hypothesis-test $p$-value.

\subsubsection{Permutation Test}

To complement the model check described above, we performed a two-sample MMD permutation test to assess whether the observed and simulated host galaxies are drawn from the same joint distribution in the \((\log M_\star,\log{\rm SFR})\) plane. The null hypothesis is

\begin{equation}
H_0:
P_{\rm obs}
\left(
\log M_\star,\log{\rm SFR}
\right)
=
P_{\rm mock}
\left(
\log M_\star,\log{\rm SFR}
\right).
\label{eq:null}
\end{equation}

For each observed--mock pair, we pooled the two samples and randomly reassigned their labels while preserving the original sample sizes. For the (b)-th permutation, we calculated the MMD statistic as

\begin{equation}
D_{\rm perm}^{2,(b)}
=
\widehat{{\rm MMD}}_u^2
\left(
X_{\rm perm}^{(b)},
Y_{\rm perm}^{(b)}
\right).
\end{equation}

The permutation \(p\)-value was calculated as

\begin{equation}
p_{\rm perm}
=
\frac{
1+
\displaystyle\sum_{b=1}^{N_{\rm perm}}
\mathcal{I}
\left[
D_{\rm perm}^{2,(b)}
\geq
D_{\rm OM}^{2}
\right]
}{
N_{\rm perm}+1
},
\end{equation}

with \(N_{\rm perm}=500\) is the number of random permutations.

For an individual observed--mock comparison, \(p_{\rm perm}<0.05\) indicates statistically significant evidence against the null hypothesis, whereas \(p_{\rm perm}\geq0.05\) indicates insufficient evidence to reject it.
To reduce sensitivity to a particular Monte Carlo realization, the permutation analysis was repeated 30 times, and we report the median \(p_{\rm perm}\).

\subsection{Results of the Redshift-conditioned Forward Modeling}

We evaluate how well the pure stellar-mass, pure-SFR, mixed, and finite-delay progenitor models reproduce the observed two-dimensional $M_\star$--${\rm SFR}$ distribution. Our primary comparison is based on redshift-stratified composite mock samples that match the observed host counts in each of the three redshift bins. We quantify the agreement between the observed and mock samples using the MMD statistics defined in Section~\ref{sec:mmd}. By matching the redshift composition of the observed sample, this approach controls for differences in the redshift distribution, allowing us to assess how well each FRB occurrence-rate prescription reproduces the joint host-galaxy $M_\star$--${\rm SFR}$ distribution at fixed redshift-bin composition.

\begin{figure*}
    \centering
    \includegraphics[width=\textwidth]{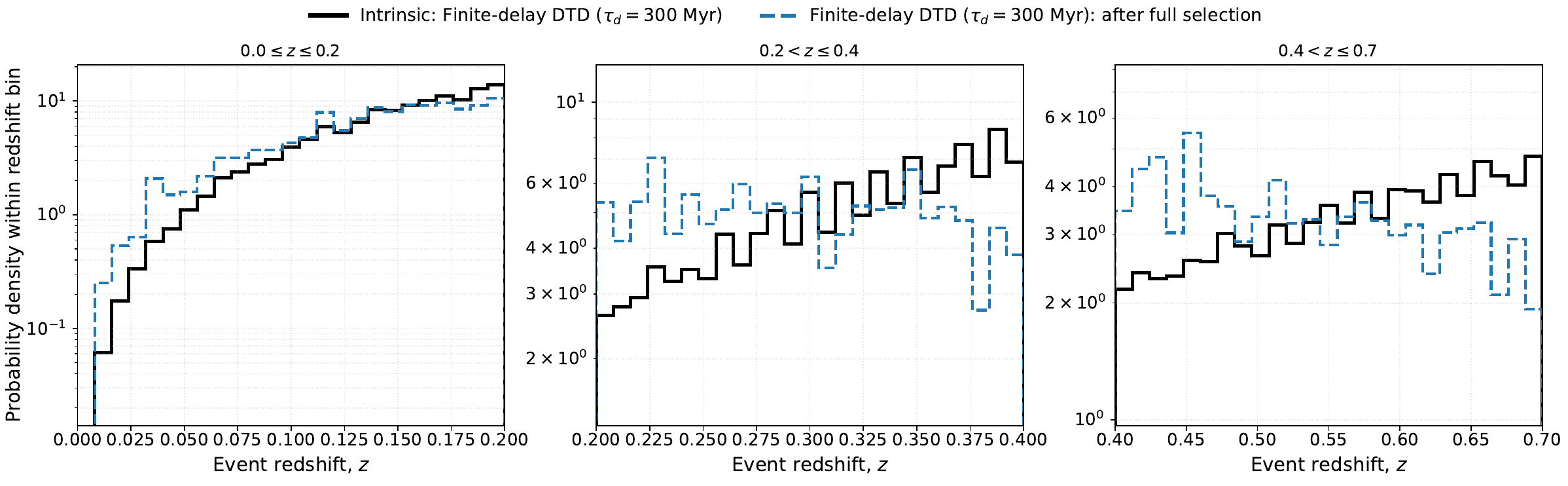}
    \caption{Simulated event-redshift probability density distributions before and after full observational selection across the three redshift intervals ($0.0 \leq z \leq 0.2$, $0.2 < z \leq 0.4$, and $0.4 < z \leq 0.7$), illustrated using the finite-delay model ($\tau_d = 300~{\rm Myr}$) as a representative case. The solid black histograms denote the intrinsic redshift distributions drawn from the constant comoving volume density (\texttt{vol\_co}) prescription in \texttt{frbpoppy}, while the dashed blue histograms show the distributions after applying radio survey selection, the scattering-time cut ($t_{\rm scat} \leq 100~{\rm ms}$), and the optical host-magnitude threshold ($m_r \leq 23.5$). Within each redshift bin, the selected CHIME, ASKAP, and DSA-110 pools are normalized individually and combined with equal weights. The pre-selection and post-selection distributions are each normalized to unit area within their respective intervals, allowing their shapes to be compared independently of the event counts. Other occurrence-rate prescriptions yield nearly identical post-selection redshift distributions.}
    \label{fig:redshift_pdf}
\end{figure*}

Before comparing the host-galaxy properties in the $M_\star$--${\rm SFR}$ plane, we first examine how the combined radio and optical selection effects modify the FRB redshift distribution within each of the three redshift bins. All progenitor models share the same underlying \texttt{vol\_co}-generated burst realizations and are subject to identical radio selection criteria. Consequently, any model-dependent differences in the final redshift distributions arise from the subsequent host-galaxy optical selection ($m_r \leq 23.5$). Since these differences are negligible after normalization, we present the finite-delay model ($\tau_{\rm d} = 300~{\rm Myr}$) in Figure~\ref{fig:redshift_pdf} as a representative example of the effects of observational selection. Within each redshift bin, we normalize the selected redshift distributions from CHIME, ASKAP, and DSA-110 separately and then average them with equal weights (1:1:1), consistent with the composite sampling strategy described in Section~\ref{sec:allocate}. 
% The resulting distributions therefore characterize the relative probability density within each redshift bin, rather than the relative event counts across bins or the absolute event rates.

As shown in Figure~\ref{fig:redshift_pdf}, the intrinsic event-redshift distribution (solid black histogram) rises with redshift across all three intervals, reflecting the increase in the differential comoving volume element after accounting for cosmological time dilation. In contrast, the combined radio fluence cut, scattering-time threshold, and optical host-detection limit ($m_r \leq 23.5$) preferentially suppress the detection of events at higher redshifts, shifting the normalized post-selection distributions (dashed blue histograms) toward lower redshifts.

In the lowest-redshift interval ($0.0 \leq z \leq 0.2$), the selected distribution continues to rise with redshift but shows a modest relative enhancement at $z \lesssim 0.12$ and a slight flattening near $z \approx 0.2$. In the intermediate interval ($0.2 < z \leq 0.4$), observational selection largely offsets the intrinsic increase in event density. While the intrinsic distribution rises by a factor of $\sim 3$ across this interval, the selected distribution remains nearly flat over $0.2 \lesssim z \lesssim 0.35$ before declining toward $z = 0.4$. The effect is most pronounced in the highest-redshift interval ($0.4 < z \leq 0.7$), where the selected distribution peaks near $z \approx 0.45$ and declines substantially toward $z = 0.7$, despite the continued increase in the intrinsic distribution.

% \begin{enumerate}
%     \item In the lowest-redshift bin ($0.0 \leq z \leq 0.2$), the selected distribution continues to rise with redshift but exhibits a slight excess at $z \lesssim 0.12$ and a modest flattening near $z \approx 0.20$ relative to the intrinsic curve.
%     \item In the intermediate-redshift bin ($0.2 < z \leq 0.4$), observational incompleteness largely counteracts the comoving volume growth: while the intrinsic density increases by a factor of $\sim 3$ across the bin, the post-selection distribution remains nearly flat between $z = 0.20$ and $0.35$ before declining toward $z = 0.40$.
%     \item In the highest-redshift bin ($0.4 < z \leq 0.7$), flux attenuation and the $m_r \leq 23.5$ host-detection cut dominate over the volume increase, inverting the redshift trend so that the selected probability density peaks near $z \approx 0.45$ and drops substantially toward $z = 0.70$.
% \end{enumerate}

\begin{figure*}[t]
    \centering

    % 第一行：两张
    \begin{subfigure}[t]{0.48\textwidth}
        \centering
        \includegraphics[width=\linewidth]{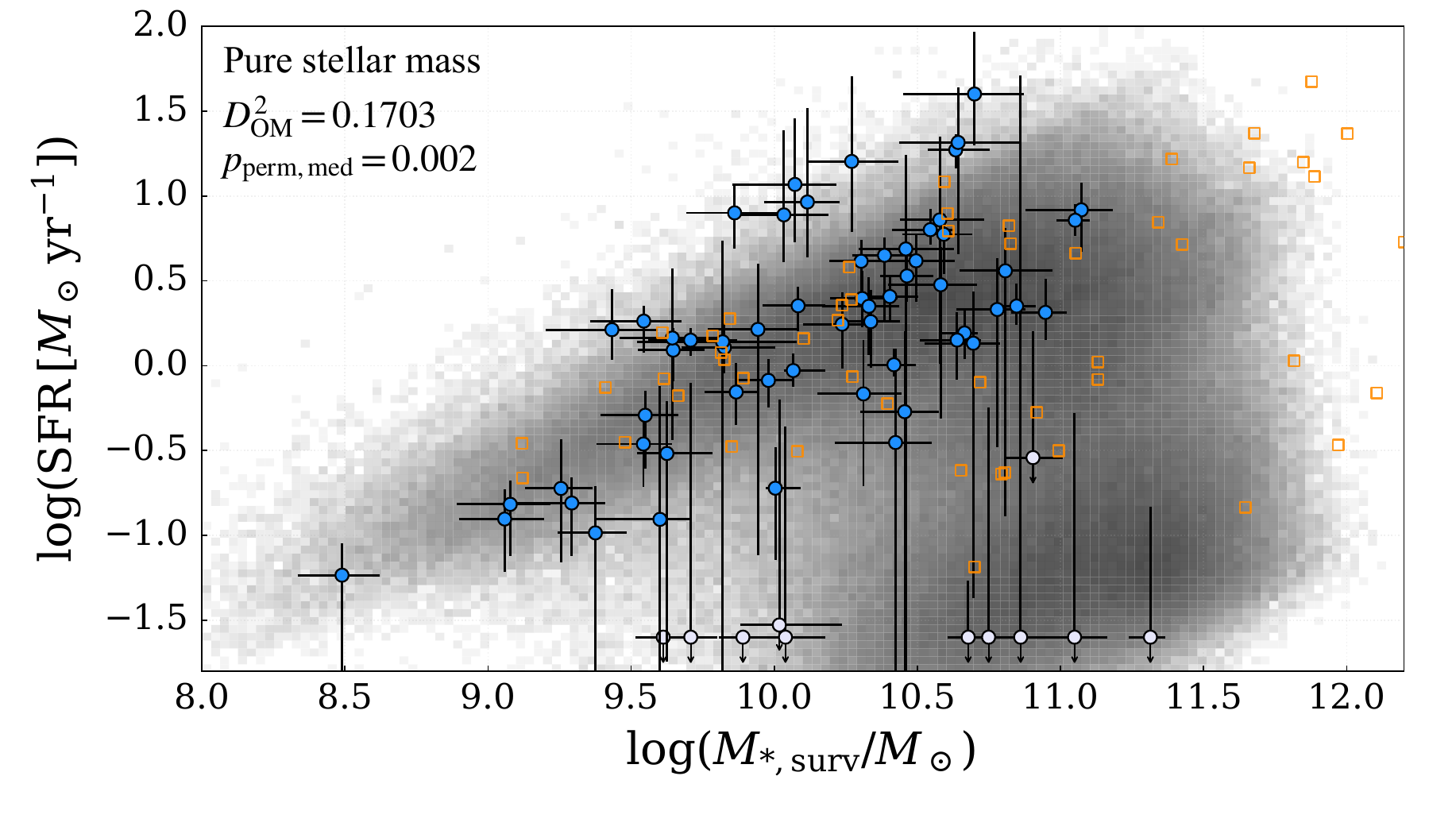}
        \caption{Pure stellar-mass model.}
        \label{fig:mass_model}
    \end{subfigure}
    \hfill
    \begin{subfigure}[t]{0.48\textwidth}
        \centering
        \includegraphics[width=\linewidth]{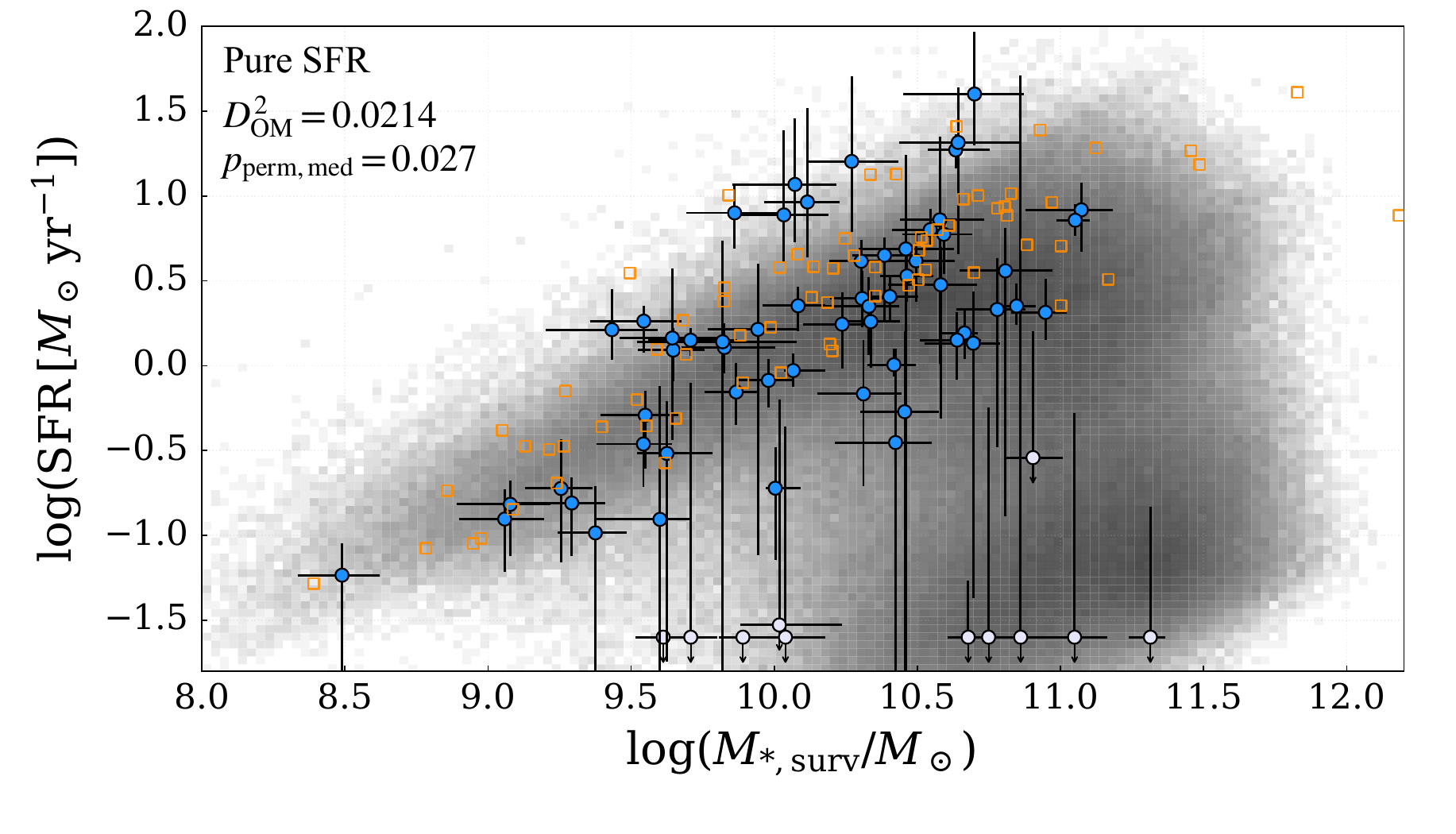}
        \caption{Pure-SFR model.}
        \label{fig:sfr_model}
    \end{subfigure}

    \vspace{0.5em}

    \begin{subfigure}[t]{0.48\textwidth}
        \centering
        \includegraphics[width=\linewidth]{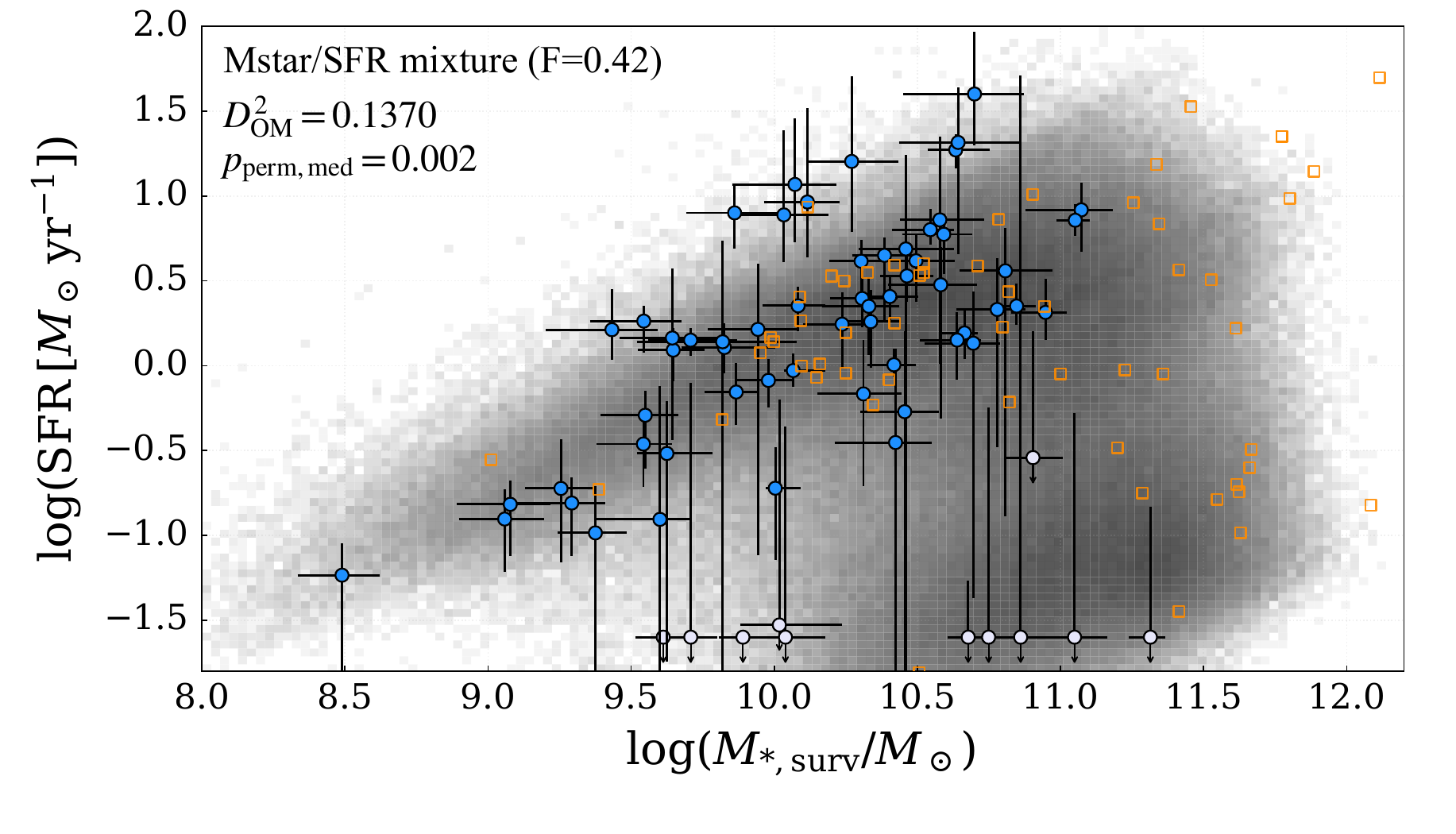}
        \caption{Mixed model.}
        \label{fig:mix_model}
    \end{subfigure}
    \hfill
    \begin{subfigure}[t]{0.48\textwidth}
        \centering
        \includegraphics[width=\linewidth]{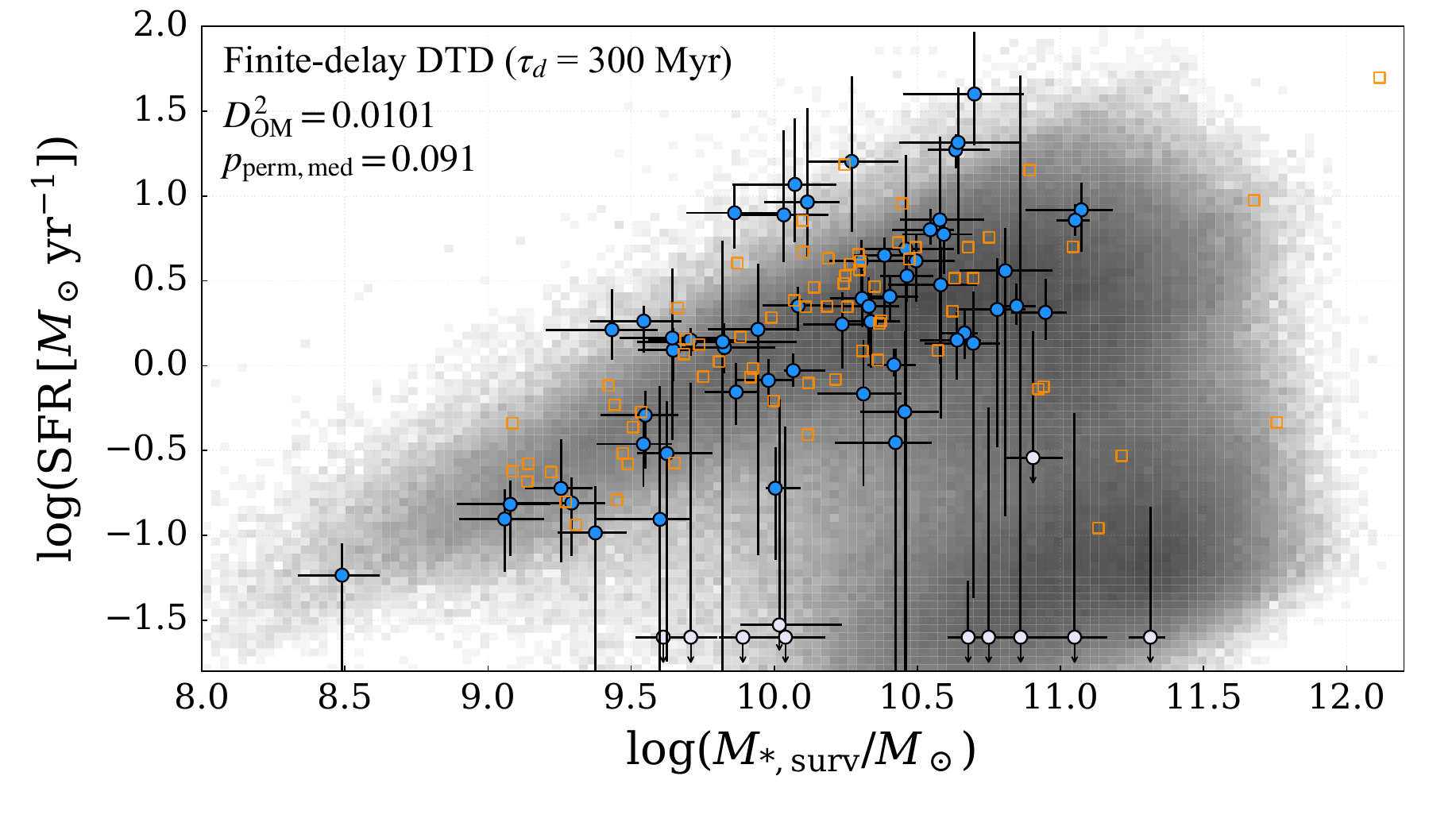}
        \caption{Finite-delay model.}
        \label{fig:delay_model}
    \end{subfigure}

    \caption{
    Comparison between the observed FRB host population and the redshift-stratified mock samples across $0.0 \leq z \leq 0.7$ (using the fiducial redshift bin boundaries of $z = 0.0, 0.2, 0.4,$ and $0.7$) in the stellar mass--SFR plane. Blue and pale circles denote observed star-forming and quiescent hosts, respectively. Open orange squares show one mock realization per prescription, with the number of mock hosts in each redshift bin matched to the observed count. Panels (a), (b), (c), and (d) correspond to the pure stellar-mass, pure-SFR, mixed ($f_{M_*} = 0.42$), and finite-delay ($\tau_d = 300~{\rm Myr}$) occurrence-rate prescriptions, respectively.
    }
    \label{fig:frame}
\end{figure*}

\begin{table*}
\centering
\begin{tabular}{lcccc}
\hline
Model &
\(D^2_{\rm OM,med}\) &
\(D^2_{\rm MM,med}\) &
\(f_{\rm reject}\) &
\(p_{\rm perm,med}\) \\
\hline
Pure stellar mass
& 0.17
& 0.00208
& 1.00
& 0.002 \\

Pure SFR
& 0.0214
& 0.00351
& 0.68
& 0.027 \\

Mixed \(f_{star}=0.42 \)
& 0.137
& 0.00225
& 1.00
& 0.002\\ 

Finite delay (\(\tau_d=300~{\rm Myr}\))
& \textbf{0.0101}
& 0.00349
& \textbf{0.21}
& \textbf{0.091} \\
\hline
\end{tabular}
\caption{
MMD-based comparison of the four FRB occurrence-rate prescriptions.
\(D^2_{\rm OM,med}\) is the median observed--mock MMD statistic over the
repeated realizations, while \(D^2_{\rm MM,med}\) characterizes the typical
finite-sample scatter between independent mock samples drawn from the same
model. The reject fraction \(f_{\rm reject}\) gives the fraction of repeated
realizations for which the observed--mock discrepancy exceeds the 95th
percentile of the mock--mock distribution. The final column gives the median
permutation-test \(p\)-value.
}
\label{tab:mmd_results}
\end{table*}

Figure \ref{fig:frame} compares the observed and simulated host populations in the stellar mass--SFR plane, while Table \ref{tab:mmd_results} summarizes the corresponding MMD statistics. Among the four occurrence-rate prescriptions, the finite-delay model yields the smallest median observed--mock discrepancy, \(D^2_{\rm OM,med}=0.0101\), followed by the pure-SFR model with \(D^2_{\rm OM,med}=0.0214\). In contrast, the pure stellar-mass and mixed models exhibit substantially larger discrepancies of 0.170 and 0.137, respectively, indicating poorer agreement with the observed two-dimensional host distribution. The median mock--mock discrepancies are similar across all four models, with \(D^2_{\rm MM,med}\simeq(2–4)\times10^{-3}\). 
% This suggests that the pronounced mismatch in the pure stellar-mass model, and the differences among the remaining models, primarily reflect differences between the predicted and observed host distributions.
These relatively small mock--mock discrepancies indicate that the observed--mock discrepancies, particularly for the pure stellar-mass and mixed models, exceed the typical level of finite-sample fluctuations within each model.

The empirical reject fractions show a similar pattern. The finite-delay model yields the lowest reject fraction, \(f_{\rm reject}=0.21\), followed by the pure-SFR model with \(f_{\rm reject}=0.68\). Both the mixed and pure stellar-mass models yield \(f_{\rm reject}=1.00\). Thus, the observed--mock discrepancy exceeds the model-internal 95th-percentile reference threshold in 21\% of realizations for the finite-delay model, compared with 68\% for the pure-SFR model and 100\% for the mixed and pure stellar-mass models.

The MMD permutation test provides a complementary assessment of the agreement between the observed and simulated host distributions. The finite-delay model yields the highest median permutation \(p\)-value of \(p_{\rm perm,med}=0.091\), followed by the pure-SFR model with \(p_{\rm perm,med}=0.027\). In contrast, the pure stellar-mass and mixed models both yield substantially lower values of \(p_{\rm perm,med}=0.002\). Thus, only the finite-delay model has a median permutation \(p\)-value above the conventional 5\% significance threshold, consistent with its better agreement with the observed two-dimensional host distribution.

Taken together, the observed--mock MMD discrepancies, the mock--mock reference distributions, the empirical reject fractions, and the MMD permutation tests consistently favor the finite-delay model over the other prescriptions. The pure-SFR model provides the next-best agreement, whereas the mixed ($f_{M_\star}=0.42$) and pure stellar-mass models show substantially poorer agreement with the observed $M_\star$--SFR distribution. The overall model preference can be summarized as

\begin{equation}
\begin{aligned}
{\rm finite\!-\!delay}
&> {\rm pure\!-\!SFR} \\
&> {\rm mixed}\;(f_{M_\star}=0.42) \\
&\gtrsim {\rm pure\ stellar\!-\!mass}.
\end{aligned}
\end{equation}

where the ordering reflects the relative agreement with the observed host distribution. The finite-delay prescription thus provides the best overall description among the models considered, while the pure stellar-mass and mixed models are strongly disfavored.
This contrasts with the one-dimensional stellar-mass CDF comparison in Section~\ref{subsec:cdf}, which favored the pure-SFR model, 
% highlighting the additional information provided by the joint $M_\star$--SFR distribution.
emphasizing the importance of considering both stellar mass and SFR when comparing FRB progenitor models.

\subsection{Redshift Dependence and Residual Low-redshift Discrepancies}

\begin{figure*}[p]
    \centering

    % 第一行：两张
    \begin{subfigure}[t]{0.45\textwidth}
        \centering
        \includegraphics[width=\linewidth]{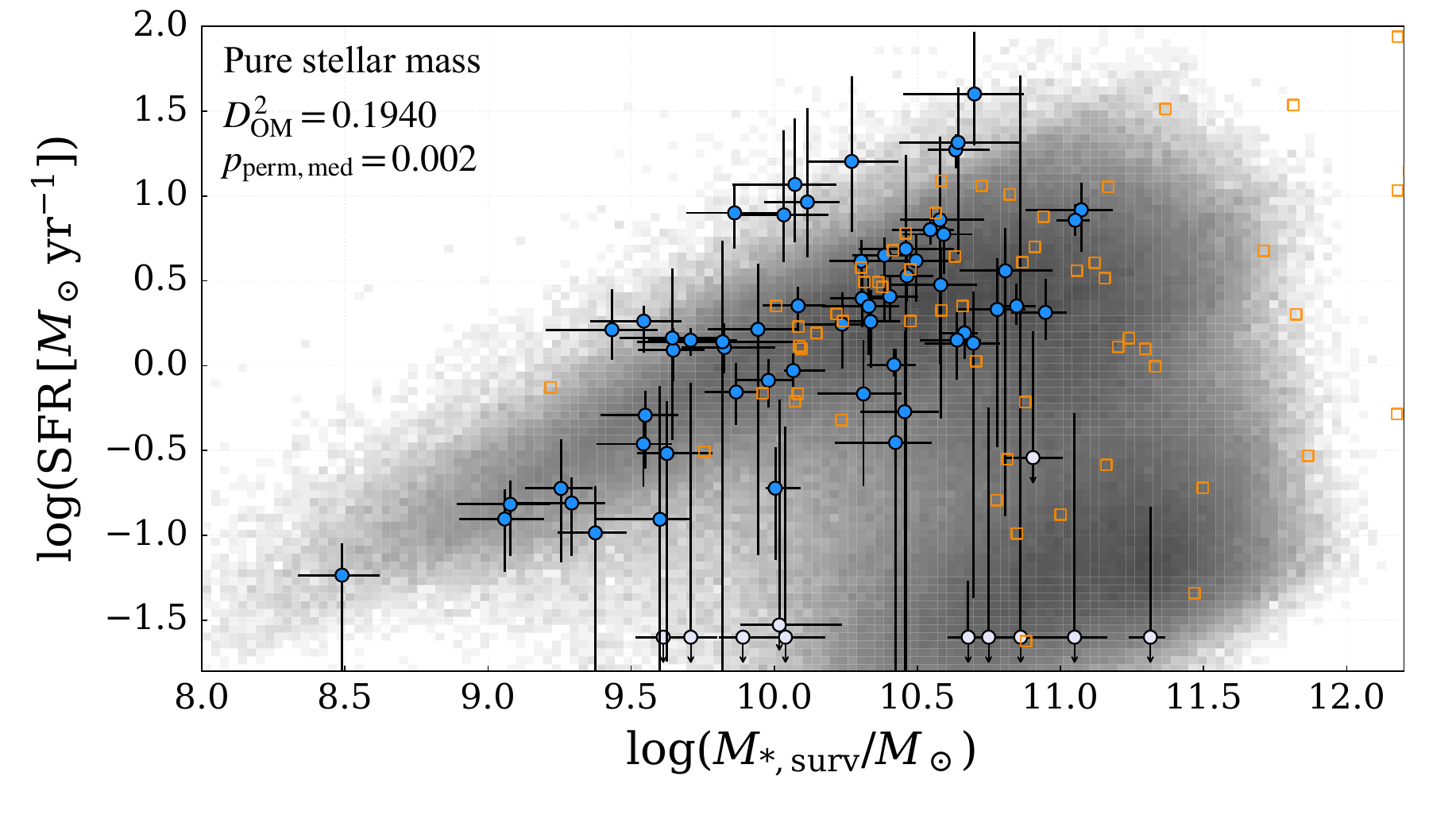}
        \caption{Pure stellar-mass model.}
        \label{fig:mass_model_015}
    \end{subfigure}
    \hfill
    \begin{subfigure}[t]{0.45\textwidth}
        \centering
        \includegraphics[width=\linewidth]{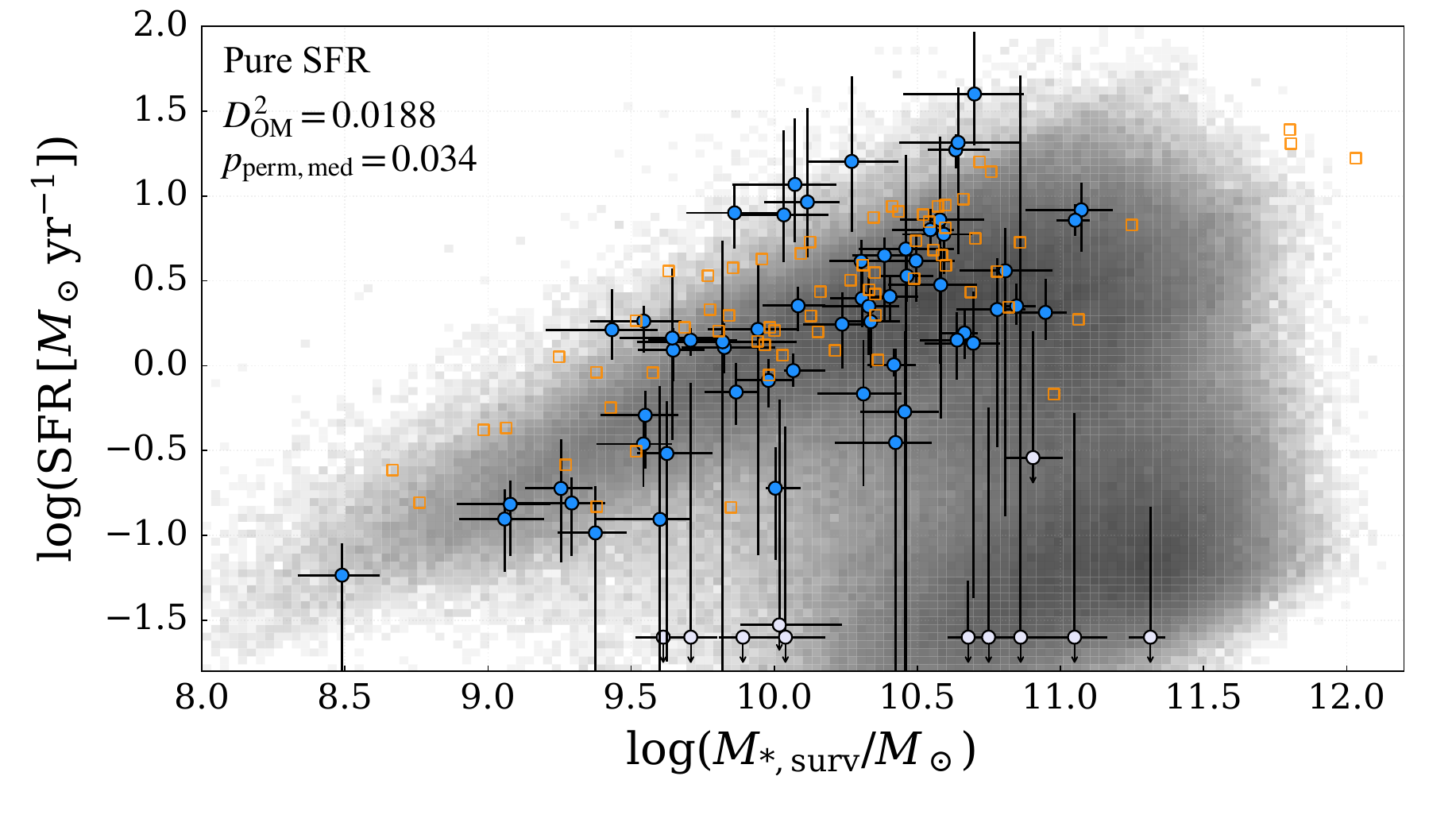}
        \caption{Pure-SFR model.}
        \label{fig:sfr_model_015}
    \end{subfigure}

    \vspace{0.3em}
    
    \begin{subfigure}[t]{0.45\textwidth}
        \centering
        \includegraphics[width=\linewidth]{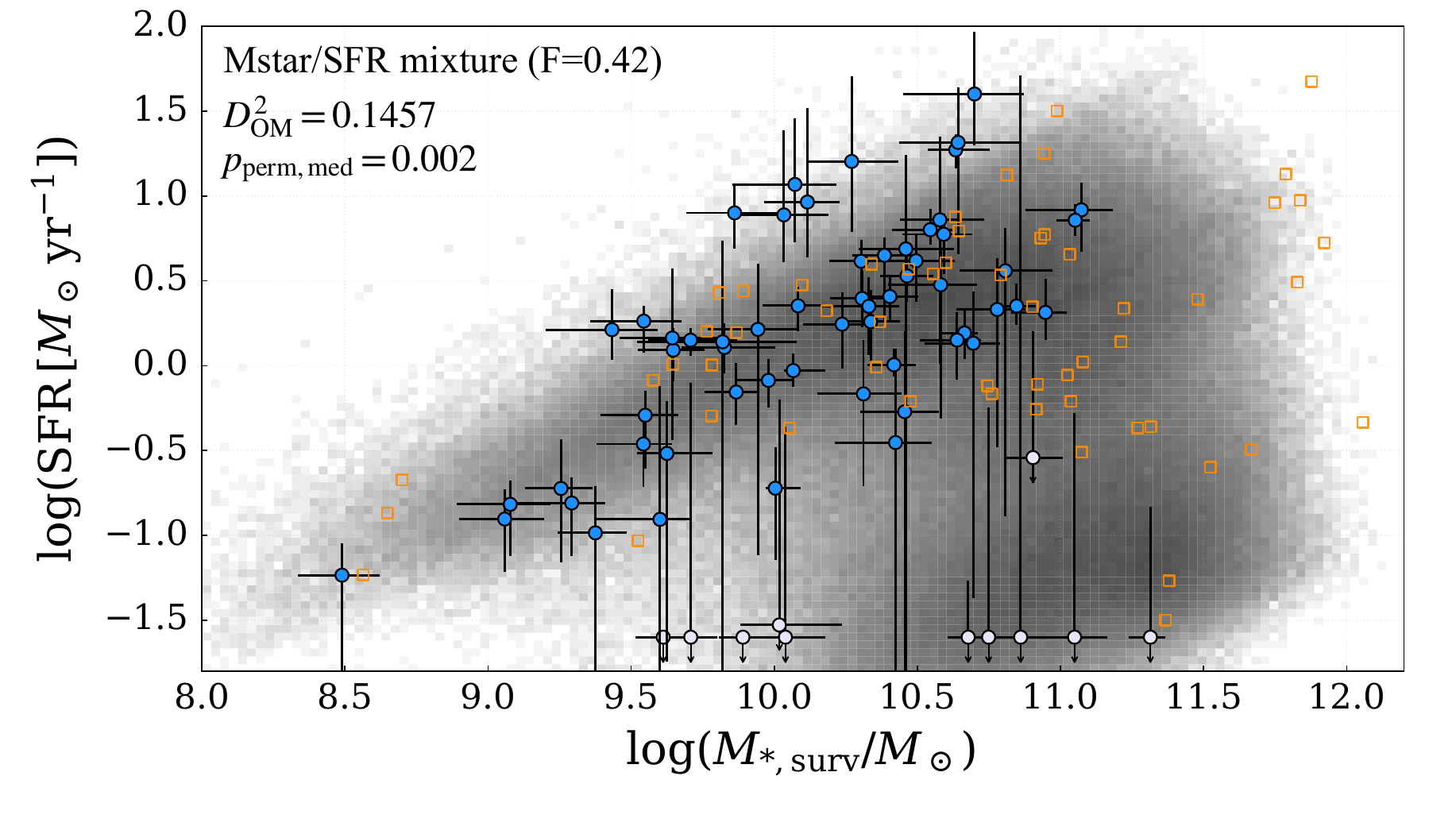}
        \caption{Mixed model.}
        \label{fig:mix_015}
    \end{subfigure}
    \hfill
    \begin{subfigure}[t]{0.45\textwidth}
        \centering
        \includegraphics[width=\linewidth]{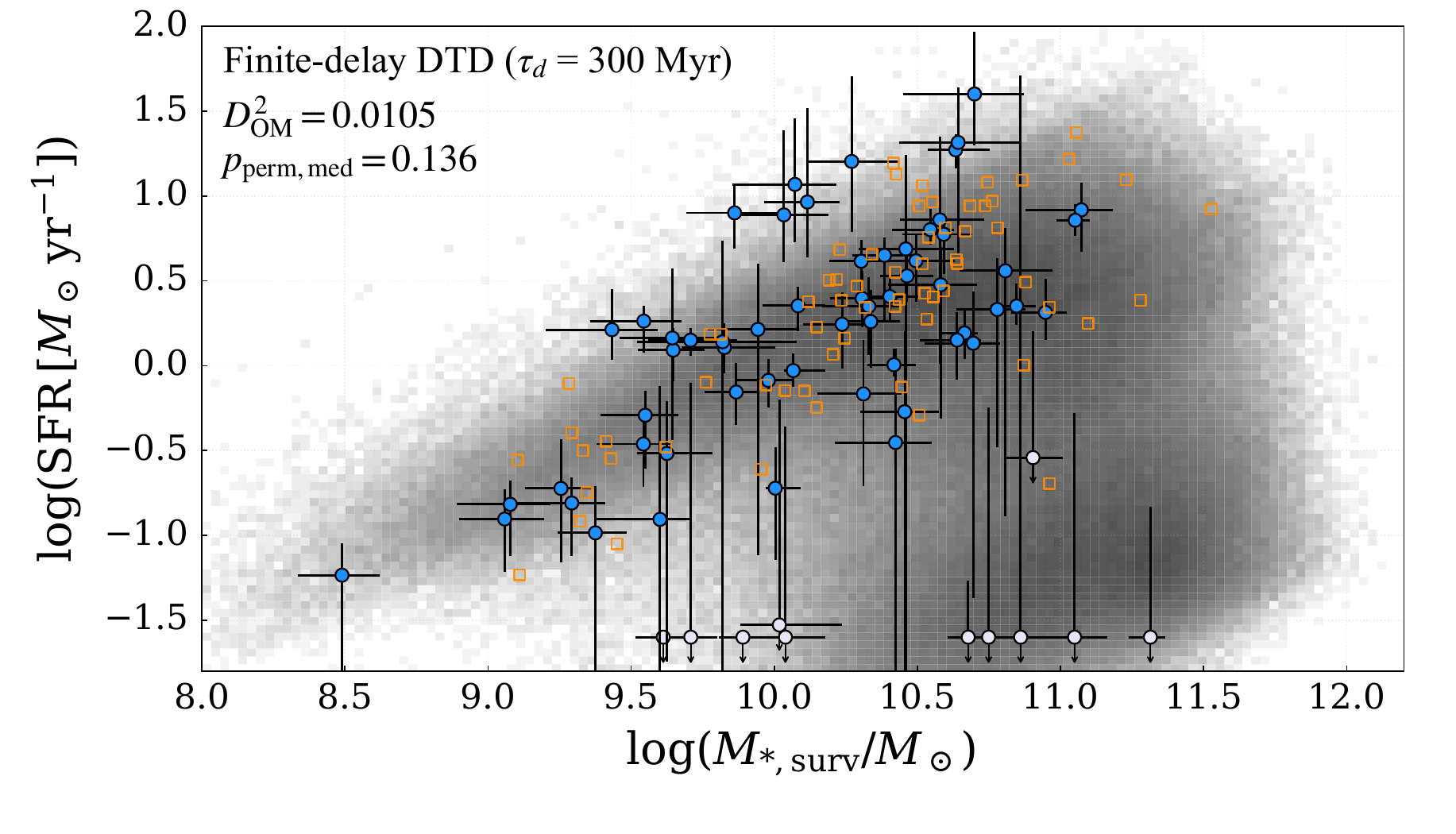}
        \caption{Finite-delay model.}
        \label{fig:finite_delay_015}
    \end{subfigure}

    \begin{subfigure}[t]{0.45\textwidth}
        \centering
        \includegraphics[width=\linewidth]{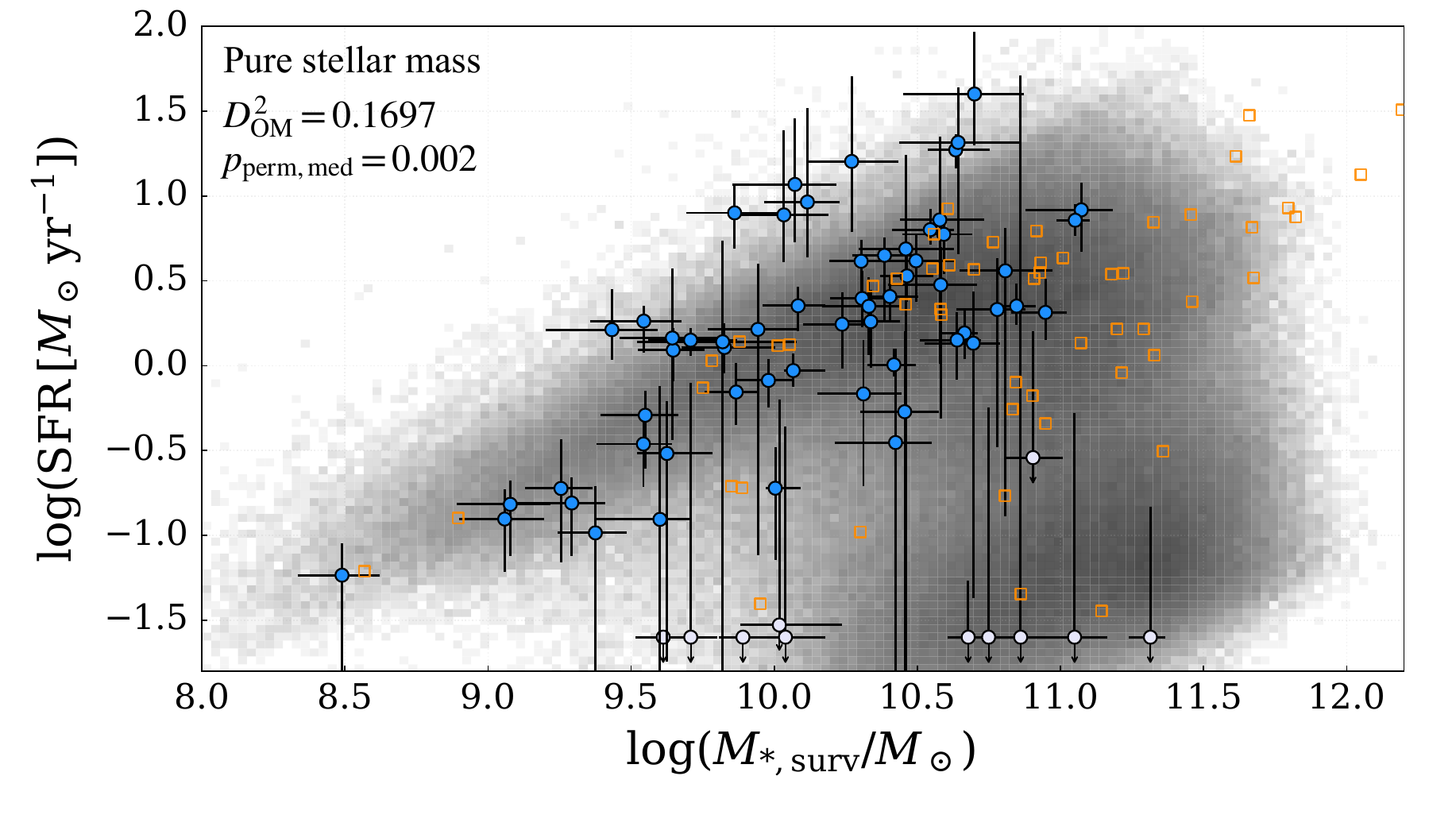}
        \caption{Pure stellar-mass model.}
        \label{fig:mass_model_025}
    \end{subfigure}
    \hfill
    \begin{subfigure}[t]{0.45\textwidth}
        \centering
        \includegraphics[width=\linewidth]{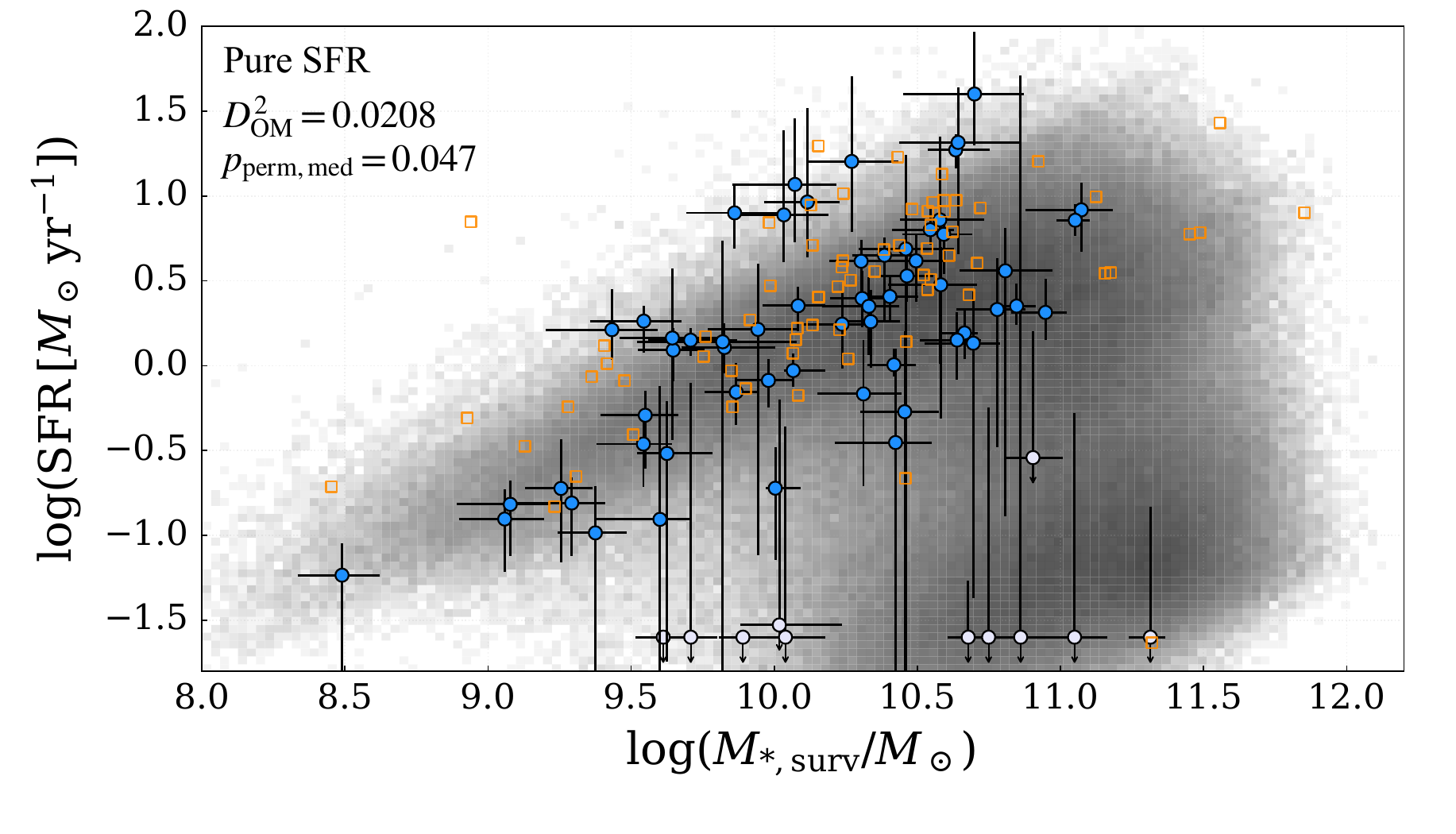}
        \caption{Pure-SFR model.}
        \label{fig:sfr_model_025}
    \end{subfigure}

    \begin{subfigure}[t]{0.45\textwidth}
        \centering
        \includegraphics[width=\linewidth]{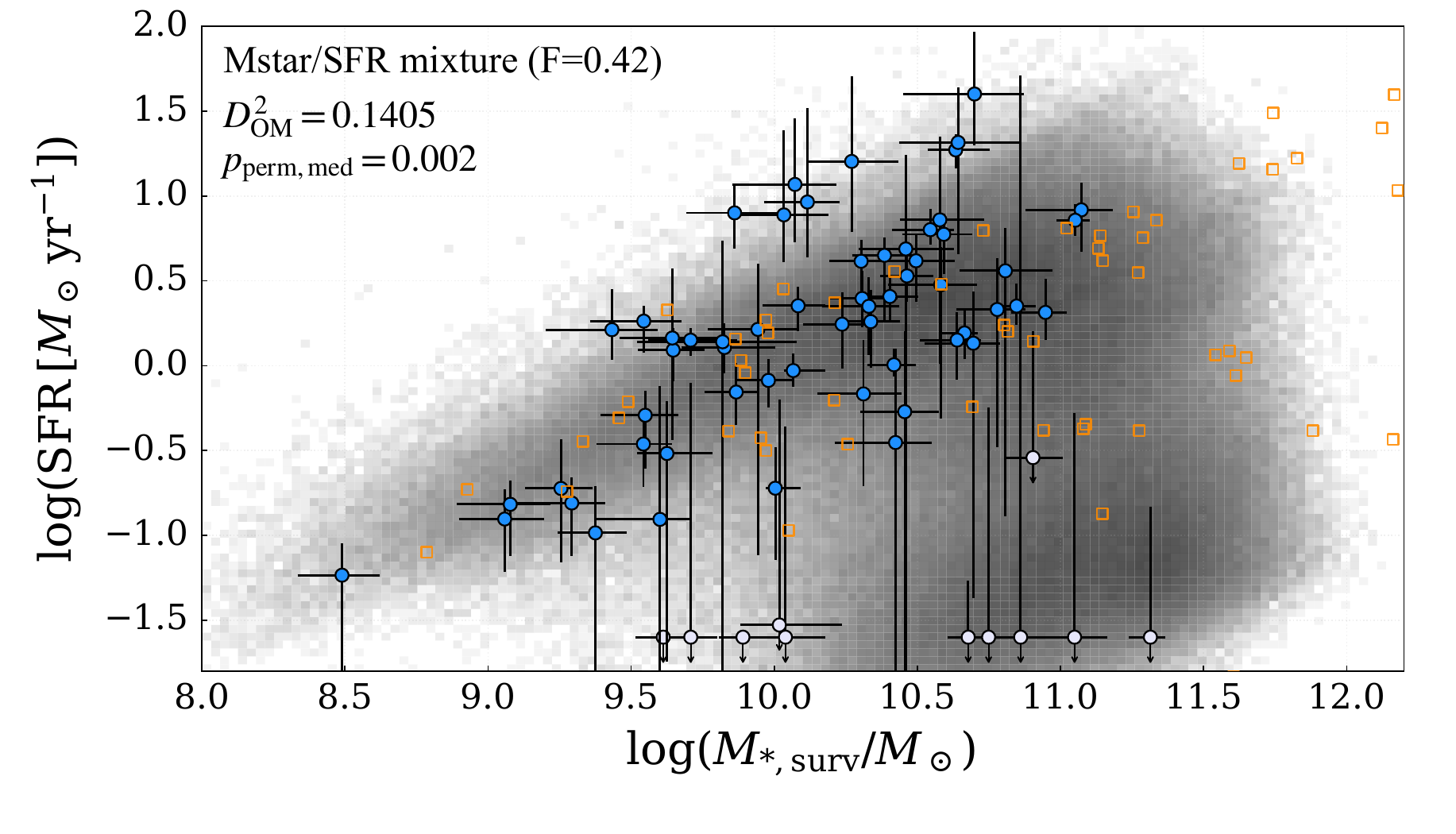}
        \caption{Mixed model.}
        \label{fig:mix_025}
    \end{subfigure}
    \hfill
    \begin{subfigure}[t]{0.45\textwidth}
        \centering
        \includegraphics[width=\linewidth]{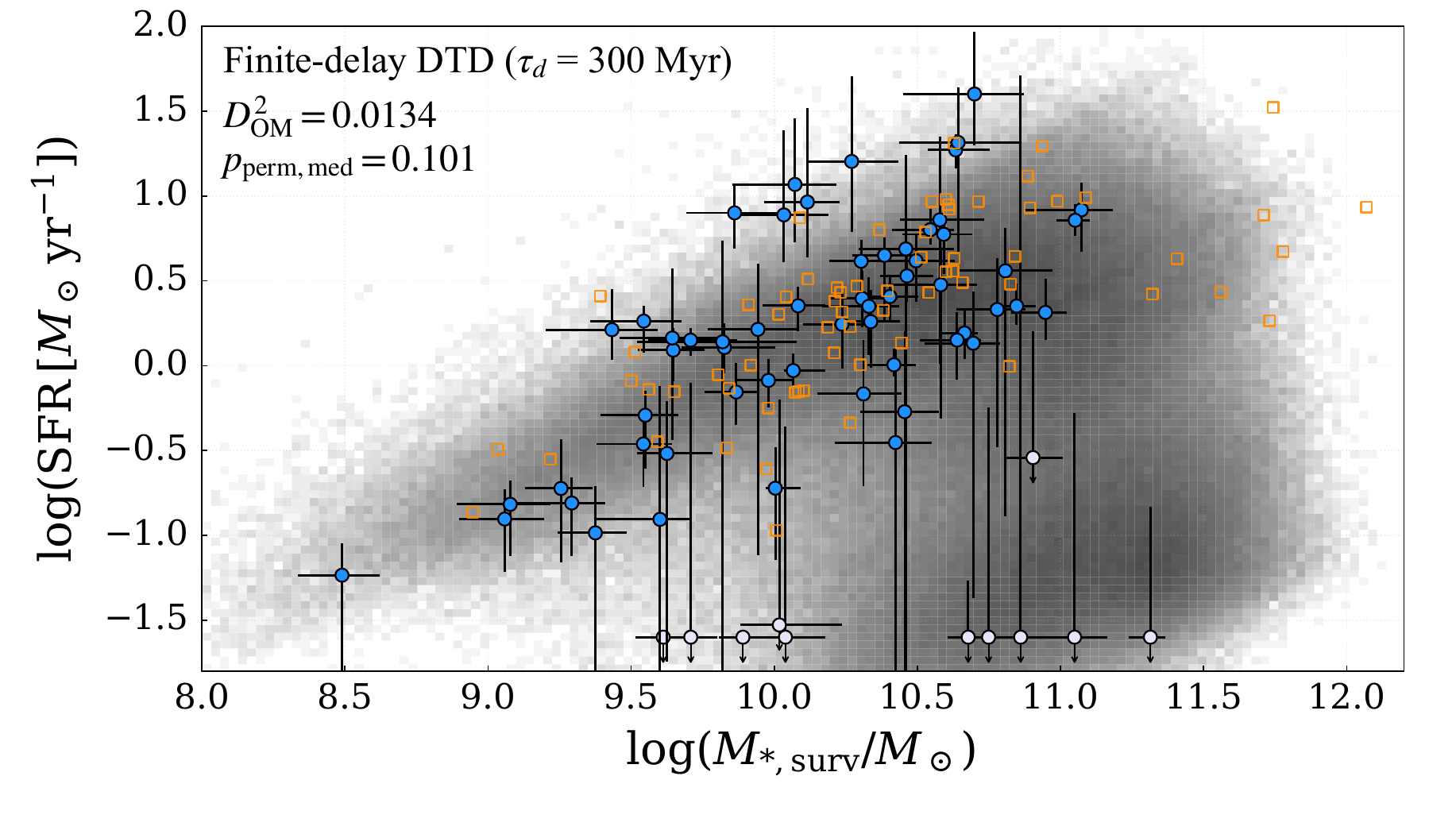}
        \caption{Finite-delay model.}
        \label{fig:finite_delay_025}
    \end{subfigure}
    \caption{
    Comparison of the results obtained using two alternative redshift-binning schemes. Panels (a)--(d) correspond to the redshift intervals $0<z<0.15$, $0.15<z<0.35$, and $0.35<z<0.7$, while panels (e)--(h) correspond to $0<z<0.25$, $0.25<z<0.45$, and $0.45<z<0.7$. The symbols and plotting conventions are the same as in Figure~\ref{fig:frame}.}
    \label{fig:redshift_frame}

\end{figure*}

To assess the robustness of our results to the adopted redshift-bin boundaries, we repeated the forward-modeling and MMD analysis using two alternative binning schemes, with the internal boundaries shifted to lower redshifts (\(0.0 \leq z \leq 0.15\), \(0.15 < z \leq 0.35\), and \(0.35 < z \leq 0.70\)) or higher redshifts (\(0.0 \leq z \leq 0.25\), \(0.25 < z \leq 0.45\), and \(0.45 < z \leq 0.70\)). The resulting distributions are displayed in Figure~\ref{fig:redshift_frame}. While the exact numerical values of \(D_{\rm OM}^2\), \(f_{\rm reject}\), and \(p_{\rm perm}\) vary with the binning scheme and Monte Carlo realization, the relative ordering of the four FRB occurrence-rate prescriptions remains invariant. The finite-delay model consistently provides the best  agreement with the observed \(M_\star\)--SFR distribution, followed by the pure-SFR model, whereas the mixed and pure stellar-mass models show substantially poorer agreement. Across all three binning schemes, the largest residual discrepancies between the simulated and observed host populations occur in the lowest-redshift bin. 
% Across all stratification schemes, however, we find that the primary residual discrepancy between the simulated and observed populations arises in the lowest-redshift bin.

The apparent redshift dependence of the model discrepancies may partly reflect differences in the statistical power of the subsamples. In particular, the highest-redshift bin contains only nine observed hosts, limiting the ability of the statistical tests to detect differences between the observed and simulated distributions. By contrast, the larger sample size in the lowest-redshift bin provides greater sensitivity to such differences. The weaker apparent discrepancies at intermediate and high redshifts therefore do not necessarily imply better agreement between the model and the underlying host populations in these regimes. The low-redshift subsample thus provides a stronger statistical constraint on the model's limitations, although larger samples are needed to establish whether the discrepancies genuinely vary with redshift.

Visual inspection of the two-dimensional distributions suggests that the residual discrepancy at low redshift is particularly evident at the high stellar-mass end. Specifically, the finite-delay model tends to produce a higher fraction of massive hosts than is observed in the lowest-redshift subsample. This discrepancy may originate from several factors, including the simplified delay-time prescription \citep{2026arXiv260709109W}, possible incompleteness and limited sample size of the observed FRB host population \citep{2021arXiv211207639S,2026arXiv260904765J}, and systematic differences between the simulated and observed galaxy populations \citep{2019MNRAS.485.4817D}.

\section{Discussion} \label{sec:discussion}
Our forward-modeling analysis in Section~\ref{sec:frbpoppy} indicates that among the four occurrence-rate prescriptions considered, the finite-delay model ($\tau_{\rm d} = 300\text{ Myr}$) provides the best agreement with the observed two-dimensional $M_\star$--SFR distribution of FRB hosts, whereas the pure stellar-mass model is strongly disfavored. Nevertheless, some discrepancies remain at low redshift. In this section, we discuss why the one- and two-dimensional comparisons favor different models, explore the implications for FRB progenitor channels, and examine the main limitations of our analysis.

\subsection{From One-dimensional Host Statistics to Forward Modeling Constraints}
In Section \ref{sec:tng_weighting}, we compared different FRB occurrence-rate models using one-dimensional stellar-mass CDFsand found that the pure-SFR model yielded the highest KS test \(p\)-value. In contrast, the full forward-modeling analysis in Section \ref{sec:frbpoppy}, which incorporates observational selection effects and considers the joint \(M_\star\)--SFR distribution, favored the finite-delay model over the pure-SFR model. The mixed model ($f_{M_\star} = 0.42$), which includes a substantial stellar-mass contribution, was strongly disfavored by both the one-dimensional KS test ($p_{\rm KS} \simeq 7.6 \times 10^{-6}$) and the two-dimensional MMD permutation test ($p_{\rm perm,med} = 0.002$).

The shift in model preference from the pure-SFR prescription in Section~\ref{sec:tng_weighting} to the finite-delay prescription in Section~\ref{sec:frbpoppy} is not contradictory but reflects two important methodological differences. First, the one-dimensional KS test considers only the marginal projection of the host population onto the stellar-mass axis and therefore does not account for the relationship between stellar mass and SFR. In contrast, the two-dimensional MMD analysis evaluates the joint distribution in the \(M_\star\)--\(\mathrm{SFR}\) plane, allowing it to distinguish models that reproduce similar stellar-mass distributions but differ in their relative populations of star-forming, green-valley, and quiescent galaxies. 

Second, whereas Section~\ref{sec:tng_weighting} applies FRB occurrence-rate weights to the optically selected TNG100 galaxy sample, the forward-modeling framework in Section~\ref{sec:frbpoppy} assigns FRB events across redshift and applies survey-specific radio selection criteria in \texttt{frbpoppy}, together with the optical host-magnitude limit. 
These differences in statistical dimensionality and observational selection can affect
the relative agreement between the models and the observed host population. The full forward-modeling analysis consequently favors the finite-delay prescription ($\tau_{\rm d}=300~{\rm Myr}$) over the pure-SFR prescription among the models considered.
% Together, the inclusion of radio selection effects and the extension to the joint $M_\star$--SFR plane break the degeneracy between instantaneous and moderately delayed star-formation tracers, revealing a clear preference for a characteristic delay timescale of several hundred Myr.

\subsection{Implications for the Connection between FRBs and Star Formation}
The pure-SFR and pure stellar-mass prescriptions represent two limiting cases for the dependence of FRB occurrence rates on host-galaxy properties \citep[e.g.,][]{2020ApJ...903..152H,2023MNRAS.518..539M}. The former assumes that the FRB occurrence rate scales with the instantaneous SFR, whereas the latter assumes proportionality to the surviving stellar mass. Recent demographic studies have generally found that FRB hosts are predominantly star-forming galaxies and that SFR-tracing models reproduce the observed host distributions more closely than pure stellar-mass-tracing models  \citep{2023ApJ...954...80G, 2024Natur.635...61S_jinshuxianyan, 2025ApJ...991...85L}. Our results are consistent with these findings: the one-dimensional stellar-mass CDF comparison favors the pure-SFR prescription, while the two-dimensional forward-modeling analysis strongly disfavors the pure stellar-mass model and instead favors the finite-delay prescription. Nevertheless, the association of some FRBs with globular clusters or massive quiescent galaxies suggests that progenitor channels involving older stellar populations also contribute \citep{2022Natur.602..585K,2025ApJ...979L..22E}. Such associations, however, do not necessarily imply that the overall FRB occurrence rate is simply proportional to the surviving stellar mass.

Motivated by the coexistence of star-forming and quiescent hosts, two-component mixture models combining instantaneous SFR and surviving stellar mass have been widely explored. Using the dispersion-measure and scattering-time distributions of CHIME FRBs, \citet{2025ApJS..277...43M} inferred a stellar-mass-tracing fraction of $f_{M_\star} \simeq 0.42$, while \citet{2026ApJ...996...78H} found that multivariate host-galaxy statistics favor a mixed progenitor population. In this work, we adopt the fixed value of $f_{M_*} = 0.42$ from \citet{2025ApJS..277...43M} to examine whether this independently motivated mixture can also reproduce the joint $M_\star$--SFR distribution of localized FRB hosts. Our forward-modeling results strongly disfavor this particular mixing fraction ($D_{\rm OM,med}^2 = 0.137$, $p_{\rm perm,med} = 0.002$), as the model predicts a substantially higher proportion of massive, quiescent hosts than observed. However, this result does not rule out two-component models more generally, and whether other mixing fractions can reproduce the observed host distribution remains to be explored.

Rather than assigning FRB occurrence rates directly in proportion to stellar mass, the finite-delay model accounts for past star formation by convolving each galaxy's star-formation history with a delay-time distribution. Observationally, \citet{2024ApJ...967...29L} analyzed the reconstructed SFHs of DSA-110 host galaxies and found support for a broad range of progenitor delay times, spanning $\sim 100~{\rm Myr}$ to $\gtrsim 2~{\rm Gyr}$. In our two-dimensional analysis, the finite-delay model ($\tau_d = 300~{\rm Myr}$) provides the closest agreement with the observed host population among the four prescriptions considered, outperforming the pure-SFR model. 
This improvement may be attributed to differences in how the two prescriptions treat galaxies with declining star formation. Under the pure-SFR prescription, galaxies with low instantaneous SFRs contribute little to the predicted FRB population, whereas the finite-delay model allows galaxies that experienced substantial star formation several hundred Myr earlier to retain non-negligible FRB occurrence rates.
Our results are therefore qualitatively consistent with \citet{2024ApJ...967...29L} in supporting a delayed contribution to FRB activity following star formation, although the two studies employ different approaches. Whereas \citet{2024ApJ...967...29L} inferred progenitor delay times from the SED-reconstructed SFHs of observed host galaxies, we reconstruct SFHs from the stellar particles of individual TNG100 galaxies and explicitly account for radio selection effects using \texttt{frbpoppy} and optical selection effects before comparing the resulting mock populations with the observed hosts in the joint $M_\star$--SFR plane.

Finally, the physical interpretation of our results warrants caution. Although our analysis favors an FRB occurrence-rate prescription that incorporates past star formation, host-galaxy demographics alone cannot uniquely identify the underlying progenitor mechanism or determine whether the observed trends arise from a single delayed channel or a mixture of distinct progenitor populations. Moreover, the adopted benchmark value of $\tau_d = 300~{\rm Myr}$ represents an effective characteristic timescale within the assumed delayed-exponential delay-time distribution, rather than a precise measurement of a physical progenitor lifetime. Across different Monte Carlo realizations in our forward-modeling tests, the optimal characteristic timescale varies empirically between approximately $150$ and $450~{\rm Myr}$. This variation reflects realization-to-realization scatter rather than a formal statistical confidence interval, but it suggests that incorporating a finite evolutionary delay of order several hundred Myr provides a better effective description of the current localized FRB host population.

\subsection{Limitations and Future Prospects}\label{sec:limitation}

Several limitations of the present analysis should be considered when interpreting the preference for a finite-delay FRB occurrence model.

One major limitation arises from the size and heterogeneity of the observational sample. 
The number of localized FRBs with secure host associations and available multi-band photometry remains limited, particularly at high redshifts ($z > 0.2$). This small sample sizes restrict the statistical power of two-dimensional distribution tests, making it difficult to determine whether the apparently smaller discrepancies at higher redshifts reflect better model agreement or simply limited sensitivity to differences between the observed and simulated populations. In addition, our observational sample is heterogeneous, comprising FRBs localized by multiple radio facilities with different sensitivities, beam patterns, triggering pipelines, and follow-up strategies. Although we approximate this heterogeneity by combining the \texttt{chime-frb}, \texttt{askap-fly}, and commissioning \texttt{DSA-110} survey models in \texttt{frbpoppy} \citep{2024ApJ...967...29L}, this three-survey approximation cannot fully reproduce the selection functions of all facilities contributing to the observational sample. 
Our treatment of optical selection is also simplified. The adopted stellar-mass-dependent dust attenuation prescription and uniform magnitude threshold ($m_r \leq 23.5$) do not fully account for the dependence of host identification on localization precision, host surface brightness, imaging depth and filter coverage, and spectroscopic completeness.

Additional observational uncertainties arises from the stellar masses and SFRs inferred from broad-band SED fitting. 
These estimates depend on photometric calibration, the adopted dust-attenuation law, stellar population synthesis models, and assumptions about the SFH. In particular, SFRs inferred from broad-band photometry are poorly constrained for faint or quiescent galaxies. As shown in Table~\ref{tab:sed_comparison_summary}, our \texttt{Prospector}-derived stellar masses are generally consistent with those compiled by \citet{2025arXiv250701270L}, whereas the SFR estimates exhibit substantially greater scatter, with pronounced discrepancies for some hosts. Such differences can shift galaxies along the SFR axis in the $M_\star$--SFR plane, potentially affecting the MMD statistics and relative model rankings. Assessing the impact of these uncertainties will be particularly important for establishing the robustness of the preferred delay timescale.

On the modeling side, the adopted delay-time distribution represents a simplified description of the connection between star formation and FRB production. 
We assumed an exponentially declining DTD characterized by a single timescale, whereas the underlying distribution may be more complex or contain contributions from multiple progenitor channels \citep{2022Natur.602..585K,2025ApJ...979L..22E}. It also remains uncertain whether repeating and apparently non-repeating FRBs trace the same progenitor-age distribution \citep{2023ApJ...954...80G}. The preferred characteristic delay should therefore be interpreted as an effective population-level timescale within the assumed DTD parameterization, rather than a uniquely determined physical progenitor delay time. 

The inferred model preference also depends on how well the simulated galaxy population represents the real Universe. 
Systematic differences between TNG100 and observed galaxies in stellar masses, SFRs, quiescent fractions, and star-formation histories could alter the simulated galaxy distribution in the $M_\star$--SFR plane and, consequently, influence the relative performance of the four FRB occurrence-rate models.

A further source of uncertainty lies in the assumptions about the intrinsic FRB population and radio propagation effects adopted in our forward model. 
The assumed luminosity function and spectral properties influence the observed burst fluxes, while the prescriptions for Galactic, intergalactic, and host-galaxy dispersion measures determine the total DM assigned to each simulated event. In particular, our simplified treatment of \(\mathrm{DM}_{\rm host}\) does not explicitly account for its possible dependence on host stellar mass, SFR, inclination, or the FRB's position within the galaxy. The scattering-time prescription introduces an additional source of uncertainty, as pulse broadening can reduce burst detectability, with effects that vary across surveys operating at different frequencies. Collectively, these assumptions may alter the redshift and host-galaxy distributions of the detectable FRB population, potentially influencing the inferred preference among the occurrence-rate models. 
% Future work should therefore assess the robustness of the model comparisons by varying the DM and scattering-time prescriptions alongside the intrinsic FRB population parameters.

Addressing these limitations will require both larger, more homogeneous samples of localized FRBs and a more flexible forward-modeling framework. Improved ultraviolet and infrared photometry, supplemented by spectroscopy where available, would provide tighter constraints on recent star formation and dust attenuation in FRB host galaxies. 
More flexible, non-parametric SFH reconstructions and propagation of the joint stellar-mass and SFR posterior distributions into the population-level comparison would help quantify the impact of uncertainties in the inferred host properties. 
On the modeling side, comparisons with independent cosmological simulations and the exploration of broader or multi-component DTDs would help assess the sensitivity of the results to assumptions about galaxy populations and progenitor delays. 
Future analyses should also incorporate more realistic survey-specific radio selection functions and host-identification completeness, while systematically varying the intrinsic FRB luminosity function, spectral properties, and DM and scattering prescriptions. 
Ultimately, joint inference of FRB population and progenitor parameters, with appropriate treatment of propagation uncertainties, would enable a more rigorous assessment of the effective delay timescale favored by our analysis and help determine whether a single delayed channel can adequately explain the observed host demographics or whether multiple progenitor populations are required.

\section{Conclusion}\label{sec:conclusion}
In this work, we investigated the connection between the occurrence rate of FRBs and the properties and star-formation histories of their host galaxies. Using galaxies from the TNG100 simulation, we compared four FRB occurrence-rate prescriptions: a pure-SFR model, a pure stellar-mass model, a mixed model with a stellar-mass-tracing fraction of $f_{M_\star}=0.42$ motivated by \citet{2025ApJS..277...43M}, and a finite-delay model in which the FRB rate depends on the past star-formation history. We incorporated radio and optical selection effects into the simulated FRB populations and compared the resulting observable host-galaxy distributions with those of the observed localized FRB hosts.

Our main conclusions are as follows:
\begin{enumerate}
    \item The one-dimensional stellar-mass comparison indicates that FRB occurrence-rate models linked to star formation reproduce the observed host stellar-mass distribution substantially better than a pure stellar-mass-tracing prescription. Among the models considered, the pure-SFR model provides the closest agreement with the observed stellar-mass CDF, while the finite-delay model also remains broadly consistent with the data. However, the one-dimensional stellar-mass distribution alone cannot effectively distinguish between instantaneous and delayed connections to star formation.
    \item The two-dimensional forward-modeling analysis provides further discriminatory power. After incorporating radio selection effects using \texttt{frbpoppy} and comparing the joint $M_\star$--SFR distributions using the MMD statistic, the finite-delay model ($\tau_{\rm d}=300~{\rm Myr}$) achieves the closest overall agreement with the observed FRB host population among the four prescriptions tested ($D^2_{\rm OM,med}=0.0101$, $f_{\rm reject}=0.21$, and $p_{\rm perm,med}=0.091$). By comparison, the pure-SFR model yields $p_{\rm perm,med}=0.027$, while both the mixed model ($f_{M_\star}=0.42$) and the pure stellar-mass model yield $p_{\rm perm,med}=0.002$. These results favor the finite-delay prescription over the other models considered, although some residual discrepancies remain.
    \item The preferred finite-delay model suggests an effective characteristic delay timescale of several hundred Myr. Across repeated Monte Carlo realizations, the optimal timescale varies from approximately $150$ to $450~{\rm Myr}$, with  $\tau_{\rm d} = 300\text{ Myr}$ adopted as the fiducial benchmark. This range reflects realization-to-realization scatter rather than a formal confidence interval or a direct measurement of the physical lifetime of a specific progenitor population. The improved agreement suggests that accounting for past star formation allows the model to  better reproduce the coexistence of star-forming, transitioning, and quiescent FRB hosts than a prescription based solely on instantaneous SFR.
    \item The relative preference for the finite-delay model remains unchanged when the redshift-bin boundaries are varied, indicating that the main conclusion is not strongly sensitive to the adopted redshift stratification. Nevertheless, residual discrepancies persist, particularly at low redshift, where the finite-delay model tends to predict a higher fraction of massive host galaxies than observed. These differences may arise from the assumed delay-time distribution, systematic differences between simulated and observed galaxy populations, uncertainties in the selection functions, or the limited size of the current localized FRB host sample.
\end{enumerate}

Overall, our results suggest that the occurrence of FRBs is more closely connected to recent star-formation activity than to accumulated stellar mass, but need not trace the instantaneous SFR directly. Among the prescriptions examined, a finite-delay connection to past star formation provides the most consistent description of the observed host-galaxy population. Larger and more homogeneous samples of localized FRBs, together with improved telescope-specific selection functions and more flexible delay-time distributions, will be essential for determining whether the inferred characteristic delay reflects a dominant progenitor channel or the combined contributions of multiple FRB progenitor populations.

%% Please use the acknowledgment and contribution environments. This will 
%% be anonomyized when the "anonymous" style option is used. 
\begin{acknowledgments}
This work is supported by the National SKA Program of China (grant Nos. 2025SKA0150100 and 2025SKA0150104), by the National Natural Science Foundation of China (NFSC) through grant 12595314, and by the China Manned Space Program through its Space Application System. 
\end{acknowledgments}

\begin{contribution}
%%This section gives authors the space to recognize author contributions. The text inside this environment is NOT counted towards the total word quanta. At a minimum, manuscripts are expected to include this text:

WSZ conceived the initial research idea and developed the research design, and contributed to manuscript writing and submission. ZTM contributed to the research design, carried out the data analysis, and prepared the initial manuscript draft. MJF contributed to the research design and data analysis, and assisted with manuscript submission. YGY and LLF contributed to the development of the research and preparation of the manuscript.

%% But authors are expected to provide more specific details, e.g. 
%%
%%SC was responsible for writing and submitting the manuscript.
%%WWM came up with the initial research concept and edited the manuscript.
%%OTS obtained the funding and edited the manuscript.
%%EBF provided the formal analysis and validation. He also edited the manuscript.
%%GEH Supervised the undergraduates, wrote the software and administers the project github and Zenodo repositories.
%%
%% Authors can use the Contributor Role Taxonomy (CRediT) at
%% for ideas on how write a good statement tailored to their needs.

\end{contribution}




\appendix

\section{Localized FRB sample and their host galaxy properties}\label{app:frb_sample}

Table~\ref{tab:host_properties} presents the 69 localized FRB host galaxies in our final sample and their physical properties inferred with \texttt{Prospector}. 
Columns~1 and~2 give the FRB name and the spectroscopic redshift $z$ compiled from the literature, respectively. Columns~3--5 report the logarithms of the stellar mass ($M_\star$), SFR, and sSFR, respectively. The sSFR is computed from each joint posterior sample as $\mathrm{sSFR} = \mathrm{SFR}/M_\star$. Columns~6 and~7 list the characteristic timescale $\tau$ and the time elapsed since the onset of star formation $t_{\rm age}$ (both in Gyr) of the adopted delayed-$\tau$ star formation history. All inferred parameters are reported as posterior medians, with uncertainties corresponding to the 16th--84th percentile intervals. Column~8 provides the reference index for the host localization and redshift measurement.
% Columns~6 and~7 list the $e$-folding timescale $\tau$ and stellar population age $t_{\rm age}$ (both in Gyr) of the adopted delayed-$\tau$ star formation history. 

% Cleaned Prospector-derived FRB host properties
% 65 unique FRB hosts.
% For FRB 20211212A and FRB 20240201A, the versions with the additional UV photometry are retained.
% For FRB 20230307A, the version with the more complete 7-band photometry is retained.
% For FRB 20220509G, the two runs used identical photometric input; the consistently named version is retained.
\startlongtable
\begin{deluxetable*}{lccccccc}
\tabletypesize{\scriptsize}
\tablewidth{0pt}
\tablecaption{Prospector-derived properties of the FRB host-galaxy sample\label{tab:host_properties}}
\tablehead{
\colhead{FRB} &
\colhead{$z$} &
\colhead{$\log_{10}(M_\star/M_\odot)$} &
\colhead{$\log_{10}[\mathrm{SFR}/(M_\odot\,\mathrm{yr}^{-1})]$} &
\colhead{$\log_{10}(\mathrm{sSFR}/\mathrm{yr}^{-1})$} &
\colhead{$\tau$ (Gyr)} &
\colhead{$t_{\rm age}$ (Gyr)} &
\colhead{Reference}
}
\startdata
FRB 20190418A & 0.071500 & $10.33_{-0.10}^{+0.09}$ & $-7.46_{-6.27}^{+5.56}$ & $-18.33_{-6.31}^{+5.60}$ & $0.32_{-0.18}^{+0.43}$ & $9.32_{-2.77}^{+2.55}$ & 1 \\
FRB 20180924B & 0.321400 & $10.34_{-0.11}^{+0.10}$ & $0.26_{-0.27}^{+0.19}$ & $-10.10_{-0.28}^{+0.24}$ & $1.04_{-0.51}^{+0.90}$ & $4.59_{-1.76}^{+2.95}$ & 2 \\
FRB 20181112A & 0.475500 & $9.43_{-0.23}^{+0.16}$ & $0.21_{-0.18}^{+0.24}$ & $-9.21_{-0.29}^{+0.38}$ & $3.50_{-2.74}^{+5.82}$ & $2.92_{-1.74}^{+3.15}$ & 3 \\
FRB 20181223C & 0.030200 & $9.38_{-0.13}^{+0.11}$ & $-0.99_{-1.97}^{+0.27}$ & $-10.40_{-1.91}^{+0.38}$ & $1.40_{-1.05}^{+1.68}$ & $7.08_{-3.23}^{+4.11}$ & 1 \\
FRB 20190303A & 0.064000 & $10.50_{-0.13}^{+0.14}$ & $0.62_{-0.24}^{+0.16}$ & $-9.91_{-0.26}^{+0.23}$ & $2.18_{-1.74}^{+3.34}$ & $6.56_{-4.22}^{+4.45}$ & 4 \\
FRB 20190523A & 0.660000 & $10.85_{-0.09}^{+0.07}$ & $0.35_{-0.11}^{+0.13}$ & $-10.50_{-0.13}^{+0.18}$ & $0.78_{-0.24}^{+0.31}$ & $4.67_{-1.41}^{+1.56}$ & 5 \\
FRB 20190608B & 0.117800 & $10.39_{-0.11}^{+0.12}$ & $0.65_{-0.39}^{+0.11}$ & $-9.79_{-0.32}^{+0.17}$ & $2.96_{-2.76}^{+4.51}$ & $6.41_{-5.15}^{+4.42}$ & 6 \\
FRB 20190714A & 0.236500 & $9.94_{-0.17}^{+0.14}$ & $0.22_{-1.26}^{+0.38}$ & $-9.77_{-1.17}^{+0.48}$ & $1.99_{-1.69}^{+4.56}$ & $5.21_{-3.06}^{+3.11}$ & 6 \\
FRB 20191001A & 0.234000 & $10.63_{-0.10}^{+0.12}$ & $1.27_{-0.11}^{+0.09}$ & $-9.35_{-0.23}^{+0.16}$ & $3.80_{-2.88}^{+5.55}$ & $4.27_{-1.99}^{+2.40}$ & 6 \\
FRB 20191106C & 0.107750 & $10.40_{-0.07}^{+0.10}$ & $0.41_{-0.14}^{+0.12}$ & $-10.01_{-0.16}^{+0.15}$ & $0.47_{-0.13}^{+0.32}$ & $2.43_{-0.57}^{+1.48}$ & 7 \\
FRB 20200223B & 0.060240 & $10.58_{-0.19}^{+0.13}$ & $0.48_{-0.79}^{+0.22}$ & $-10.15_{-0.58}^{+0.28}$ & $1.59_{-1.37}^{+2.22}$ & $6.51_{-4.73}^{+4.47}$ & 7 \\
FRB 20200430A & 0.160000 & $9.25_{-0.12}^{+0.11}$ & $-0.72_{-0.44}^{+0.29}$ & $-9.98_{-0.46}^{+0.32}$ & $1.62_{-1.19}^{+2.69}$ & $5.87_{-3.26}^{+3.69}$ & 6 \\
FRB 20200906A & 0.368800 & $10.27_{-0.16}^{+0.16}$ & $1.20_{-0.42}^{+0.50}$ & $-9.04_{-0.58}^{+0.62}$ & $4.88_{-3.63}^{+6.18}$ & $2.26_{-1.60}^{+4.72}$ & 8 \\
FRB 20210320C & 0.279600 & $10.07_{-0.22}^{+0.15}$ & $1.06_{-0.34}^{+0.40}$ & $-9.00_{-0.48}^{+0.51}$ & $4.30_{-3.10}^{+5.32}$ & $2.07_{-1.33}^{+3.49}$ & 9 \\
FRB 20210603A & 0.177200 & $11.05_{-0.11}^{+0.12}$ & $-4.34_{-7.81}^{+3.18}$ & $-15.31_{-7.91}^{+3.17}$ & $0.32_{-0.17}^{+0.37}$ & $6.85_{-2.54}^{+2.55}$ & 10 \\
FRB 20210807D & 0.129300 & $10.68_{-0.07}^{+0.06}$ & $-9.70_{-5.30}^{+7.04}$ & $-20.35_{-5.35}^{+7.04}$ & $0.26_{-0.13}^{+0.40}$ & $9.11_{-2.39}^{+1.81}$ & 9 \\
FRB 20211127I & 0.046900 & $10.04_{-0.11}^{+0.14}$ & $-1.62_{-2.23}^{+0.91}$ & $-11.66_{-2.28}^{+0.94}$ & $0.16_{-0.04}^{+0.12}$ & $2.03_{-0.78}^{+1.26}$ & 9 \\
FRB 20211212A & 0.070700 & $10.07_{-0.03}^{+0.11}$ & $-0.03_{-0.10}^{+0.10}$ & $-10.12_{-0.12}^{+0.11}$ & $0.28_{-0.08}^{+0.19}$ & $1.70_{-0.44}^{+0.97}$ & 9 \\
FRB 20220105A & 0.278400 & $9.82_{-0.30}^{+0.26}$ & $0.14_{-2.10}^{+0.60}$ & $-9.67_{-2.41}^{+0.76}$ & $1.83_{-1.53}^{+5.72}$ & $4.67_{-2.98}^{+3.57}$ & 9 \\
FRB 20220307B & 0.248120 & $10.46_{-0.17}^{+0.17}$ & $0.68_{-3.13}^{+0.56}$ & $-9.86_{-2.94}^{+0.67}$ & $1.30_{-1.08}^{+5.01}$ & $4.49_{-2.57}^{+3.57}$ & 11 \\
FRB 20220310F & 0.477960 & $10.31_{-0.11}^{+0.12}$ & $0.40_{-0.17}^{+0.17}$ & $-9.92_{-0.23}^{+0.22}$ & $0.87_{-0.42}^{+1.00}$ & $3.66_{-1.53}^{+3.33}$ & 11 \\
FRB 20220418A & 0.622000 & $10.54_{-0.13}^{+0.08}$ & $0.80_{-0.09}^{+0.12}$ & $-9.73_{-0.14}^{+0.20}$ & $1.10_{-0.61}^{+0.80}$ & $3.83_{-1.88}^{+1.81}$ & 11 \\
FRB 20220509G & 0.089400 & $9.89_{-0.08}^{+0.07}$ & $-10.96_{-4.04}^{+7.34}$ & $-20.82_{-4.12}^{+7.43}$ & $0.28_{-0.14}^{+0.41}$ & $10.08_{-2.33}^{+1.63}$ & 11 \\
FRB 20220529A & 0.183900 & $10.31_{-0.16}^{+0.13}$ & $-0.17_{-0.54}^{+0.32}$ & $-10.52_{-0.48}^{+0.39}$ & $1.06_{-0.76}^{+0.99}$ & $5.76_{-3.27}^{+4.12}$ & 12 \\
FRB 20220717A & 0.362950 & $10.64_{-0.21}^{+0.22}$ & $1.32_{-0.67}^{+0.32}$ & $-9.40_{-0.69}^{+0.56}$ & $3.37_{-2.52}^{+5.20}$ & $4.22_{-2.68}^{+3.16}$ & 13 \\
FRB 20220725A & 0.192600 & $10.58_{-0.14}^{+0.15}$ & $0.86_{-0.84}^{+0.48}$ & $-9.79_{-0.74}^{+0.61}$ & $2.11_{-1.84}^{+5.00}$ & $4.47_{-2.68}^{+3.91}$ & 9 \\
FRB 20220825A & 0.241400 & $10.12_{-0.15}^{+0.11}$ & $0.97_{-0.33}^{+0.55}$ & $-9.13_{-0.44}^{+0.66}$ & $4.67_{-3.03}^{+5.88}$ & $2.73_{-1.99}^{+3.88}$ & 11 \\
FRB 20220912A & 0.077100 & $9.71_{-0.14}^{+0.09}$ & $-6.50_{-8.50}^{+4.87}$ & $-16.14_{-8.59}^{+4.92}$ & $0.31_{-0.17}^{+0.58}$ & $7.73_{-3.24}^{+2.79}$ & 14 \\
FRB 20220914A & 0.113900 & $9.54_{-0.16}^{+0.10}$ & $-0.46_{-0.26}^{+0.15}$ & $-10.02_{-0.28}^{+0.23}$ & $2.00_{-1.43}^{+1.72}$ & $7.00_{-4.05}^{+2.95}$ & 11 \\
FRB 20220920A & 0.158240 & $10.30_{-0.11}^{+0.09}$ & $0.62_{-0.18}^{+0.13}$ & $-9.70_{-0.24}^{+0.22}$ & $4.05_{-2.42}^{+5.02}$ & $7.64_{-3.29}^{+2.36}$ & 11 \\
FRB 20221012A & 0.284670 & $11.31_{-0.08}^{+0.05}$ & $-7.45_{-7.55}^{+5.49}$ & $-18.78_{-7.55}^{+5.55}$ & $0.28_{-0.14}^{+0.32}$ & $8.24_{-1.89}^{+1.35}$ & 11 \\
FRB 20221101B & 0.239500 & $10.70_{-0.25}^{+0.17}$ & $1.60_{-0.30}^{+0.37}$ & $-9.11_{-0.47}^{+0.63}$ & $4.29_{-3.10}^{+6.55}$ & $2.85_{-2.11}^{+3.13}$ & 15 \\
FRB 20221106A & 0.204400 & $10.95_{-0.12}^{+0.07}$ & $0.31_{-0.16}^{+0.20}$ & $-10.61_{-0.22}^{+0.24}$ & $1.19_{-0.43}^{+0.49}$ & $7.06_{-2.45}^{+2.39}$ & 9 \\
FRB 20221116A & 0.276400 & $10.86_{-0.18}^{+0.13}$ & $-1.73_{-8.71}^{+2.47}$ & $-12.63_{-8.79}^{+2.64}$ & $0.40_{-0.25}^{+0.88}$ & $5.77_{-2.77}^{+2.92}$ & 15 \\
FRB 20221219A & 0.553000 & $10.67_{-0.08}^{+0.05}$ & $0.19_{-0.16}^{+0.15}$ & $-10.47_{-0.17}^{+0.19}$ & $1.13_{-0.33}^{+0.28}$ & $6.27_{-1.69}^{+1.14}$ & 15 \\
FRB 20230124A & 0.093900 & $9.63_{-0.11}^{+0.16}$ & $-0.52_{-1.20}^{+0.31}$ & $-10.21_{-1.05}^{+0.29}$ & $0.61_{-0.48}^{+2.41}$ & $3.27_{-1.85}^{+5.91}$ & 15 \\
FRB 20230203A & 0.146400 & $10.78_{-0.14}^{+0.10}$ & $0.33_{-0.82}^{+0.30}$ & $-10.49_{-0.68}^{+0.34}$ & $1.07_{-0.80}^{+1.26}$ & $5.81_{-3.21}^{+3.76}$ & 16 \\
FRB 20230216A & 0.531000 & $9.86_{-0.17}^{+0.19}$ & $0.90_{-0.21}^{+0.17}$ & $-8.96_{-0.40}^{+0.32}$ & $4.47_{-3.04}^{+6.00}$ & $2.10_{-1.12}^{+2.96}$ & 15 \\
FRB 20230222B & 0.110000 & $10.42_{-0.09}^{+0.08}$ & $0.01_{-0.07}^{+0.09}$ & $-10.40_{-0.13}^{+0.14}$ & $1.73_{-0.58}^{+0.59}$ & $8.28_{-2.49}^{+2.72}$ & 16 \\
FRB 20230307A & 0.270600 & $10.90_{-0.10}^{+0.10}$ & $-0.55_{-4.08}^{+0.58}$ & $-11.45_{-4.07}^{+0.57}$ & $0.52_{-0.32}^{+0.48}$ & $5.16_{-1.68}^{+2.40}$ & 15 \\
FRB 20230613A & 0.392300 & $10.03_{-0.17}^{+0.16}$ & $0.89_{-0.28}^{+0.50}$ & $-9.14_{-0.41}^{+0.63}$ & $4.63_{-3.32}^{+5.86}$ & $2.94_{-2.22}^{+3.65}$ & 17 \\
FRB 20230626A & 0.327000 & $10.64_{-0.13}^{+0.08}$ & $0.15_{-0.23}^{+0.17}$ & $-10.50_{-0.24}^{+0.21}$ & $1.17_{-0.62}^{+0.60}$ & $6.43_{-3.02}^{+2.55}$ & 15 \\
FRB 20230628A & 0.127000 & $9.55_{-0.16}^{+0.12}$ & $-0.29_{-0.32}^{+0.15}$ & $-9.88_{-0.29}^{+0.23}$ & $2.53_{-2.12}^{+2.72}$ & $7.16_{-5.14}^{+2.99}$ & 15 \\
FRB 20230703A & 0.118400 & $10.24_{-0.14}^{+0.11}$ & $0.24_{-0.26}^{+0.19}$ & $-10.01_{-0.30}^{+0.25}$ & $1.94_{-1.27}^{+2.62}$ & $6.91_{-3.65}^{+3.65}$ & 16 \\
FRB 20230708A & 0.105000 & $9.06_{-0.16}^{+0.14}$ & $-0.90_{-0.31}^{+0.18}$ & $-9.99_{-0.31}^{+0.25}$ & $2.04_{-1.51}^{+2.30}$ & $6.92_{-4.05}^{+3.42}$ & 9 \\
FRB 20230712A & 0.452500 & $10.46_{-0.16}^{+0.12}$ & $-0.27_{-1.66}^{+0.48}$ & $-10.73_{-1.62}^{+0.50}$ & $0.58_{-0.37}^{+0.79}$ & $4.39_{-2.10}^{+3.01}$ & 15 \\
FRB 20230902A & 0.361900 & $9.65_{-0.12}^{+0.11}$ & $0.09_{-0.18}^{+0.14}$ & $-9.57_{-0.19}^{+0.19}$ & $3.36_{-2.17}^{+4.52}$ & $5.89_{-2.84}^{+2.58}$ & 9 \\
FRB 20230907D & 0.463800 & $11.05_{-0.06}^{+0.05}$ & $0.86_{-0.09}^{+0.10}$ & $-10.19_{-0.11}^{+0.14}$ & $1.56_{-0.46}^{+0.44}$ & $6.87_{-1.77}^{+1.23}$ & 17 \\
FRB 20230926A & 0.055300 & $10.70_{-0.17}^{+0.09}$ & $0.13_{-1.48}^{+0.30}$ & $-10.60_{-1.28}^{+0.35}$ & $1.26_{-1.00}^{+1.23}$ & $7.16_{-4.23}^{+3.75}$ & 16 \\
FRB 20231005A & 0.071300 & $10.02_{-0.14}^{+0.22}$ & $-1.54_{-2.43}^{+1.16}$ & $-11.51_{-2.43}^{+0.96}$ & $0.24_{-0.11}^{+1.20}$ & $2.77_{-0.97}^{+5.54}$ & 16 \\
FRB 20231020B & 0.477500 & $9.87_{-0.11}^{+0.08}$ & $-0.16_{-0.20}^{+0.17}$ & $-10.02_{-0.22}^{+0.20}$ & $1.10_{-0.53}^{+0.73}$ & $4.75_{-1.92}^{+1.84}$ & 17 \\
FRB 20231025B & 0.323800 & $9.98_{-0.11}^{+0.09}$ & $-0.09_{-0.16}^{+0.13}$ & $-10.06_{-0.20}^{+0.16}$ & $1.89_{-0.94}^{+0.74}$ & $7.22_{-2.93}^{+1.88}$ & 16 \\
FRB 20231120A & 0.036800 & $10.42_{-0.21}^{+0.13}$ & $-0.46_{-2.31}^{+0.55}$ & $-10.89_{-2.12}^{+0.59}$ & $0.77_{-0.60}^{+1.30}$ & $6.02_{-3.80}^{+4.27}$ & 15 \\
FRB 20231123A & 0.072900 & $9.60_{-0.23}^{+0.10}$ & $-0.90_{-4.37}^{+0.79}$ & $-10.51_{-4.37}^{+0.93}$ & $1.20_{-0.99}^{+2.83}$ & $7.00_{-4.00}^{+3.90}$ & 16 \\
FRB 20231123B & 0.262100 & $11.07_{-0.19}^{+0.11}$ & $0.92_{-0.24}^{+0.16}$ & $-10.17_{-0.25}^{+0.24}$ & $1.30_{-0.95}^{+1.07}$ & $5.73_{-3.61}^{+3.43}$ & 15 \\
FRB 20231204A & 0.064400 & $10.59_{-0.14}^{+0.10}$ & $0.77_{-0.24}^{+0.12}$ & $-9.84_{-0.27}^{+0.22}$ & $2.76_{-2.16}^{+4.07}$ & $7.15_{-4.69}^{+3.87}$ & 16 \\
FRB 20231206A & 0.065900 & $10.81_{-0.16}^{+0.16}$ & $0.56_{-1.44}^{+0.26}$ & $-10.35_{-1.19}^{+0.30}$ & $0.98_{-0.85}^{+1.84}$ & $4.85_{-3.44}^{+5.28}$ & 16 \\
FRB 20231220A & 0.335500 & $10.49_{-0.09}^{+0.09}$ & $0.53_{-0.15}^{+0.13}$ & $-9.93_{-0.21}^{+0.19}$ & $1.68_{-0.76}^{+1.08}$ & $5.86_{-2.00}^{+2.64}$ & 18 \\
FRB 20231223C & 0.105900 & $10.75_{-0.10}^{+0.11}$ & $-4.22_{-8.50}^{+3.45}$ & $-15.00_{-8.66}^{+3.49}$ & $0.31_{-0.17}^{+0.54}$ & $6.29_{-1.75}^{+3.12}$ & 16 \\
FRB 20231226A & 0.156900 & $9.82_{-0.15}^{+0.18}$ & $0.11_{-0.15}^{+0.14}$ & $-9.74_{-0.16}^{+0.15}$ & $0.74_{-0.41}^{+1.86}$ & $2.82_{-1.27}^{+4.28}$ & 9 \\
FRB 20240114A & 0.130600 & $8.49_{-0.16}^{+0.13}$ & $-1.23_{-0.57}^{+0.19}$ & $-9.76_{-0.53}^{+0.27}$ & $2.57_{-2.23}^{+5.77}$ & $5.85_{-3.77}^{+4.36}$ & 19 \\
FRB 20240201A & 0.042729 & $10.00_{-0.03}^{+0.09}$ & $-0.72_{-0.43}^{+0.24}$ & $-10.76_{-0.41}^{+0.26}$ & $0.21_{-0.09}^{+0.12}$ & $1.72_{-0.50}^{+0.78}$ & 9 \\
FRB 20240210A & 0.023686 & $9.71_{-0.15}^{+0.16}$ & $0.15_{-0.09}^{+0.07}$ & $-9.57_{-0.21}^{+0.22}$ & $4.36_{-3.02}^{+5.75}$ & $6.25_{-3.04}^{+3.98}$ & 9 \\
FRB 20240213A & 0.118500 & $10.38_{-0.16}^{+0.11}$ & $0.35_{-0.28}^{+0.17}$ & $-10.01_{-0.30}^{+0.25}$ & $2.29_{-1.70}^{+2.23}$ & $7.70_{-4.71}^{+2.86}$ & 18 \\
FRB 20240215A & 0.210000 & $9.57_{-0.19}^{+0.13}$ & $0.26_{-0.18}^{+0.09}$ & $-9.30_{-0.21}^{+0.25}$ & $3.42_{-3.23}^{+6.66}$ & $3.07_{-2.24}^{+2.45}$ & 18 \\
FRB 20240229A & 0.287000 & $10.13_{-0.12}^{+0.10}$ & $0.35_{-0.15}^{+0.11}$ & $-9.74_{-0.17}^{+0.15}$ & $2.14_{-1.41}^{+2.80}$ & $5.83_{-3.00}^{+3.01}$ & 18 \\
FRB 20240304A & 0.242300 & $9.64_{-0.18}^{+0.17}$ & $0.16_{-0.61}^{+0.39}$ & $-9.51_{-0.64}^{+0.55}$ & $3.32_{-2.67}^{+5.27}$ & $4.60_{-2.89}^{+3.59}$ & 9 \\
FRB 20240310A & 0.127000 & $9.29_{-0.23}^{+0.12}$ & $-0.81_{-0.31}^{+0.15}$ & $-10.12_{-0.22}^{+0.19}$ & $1.00_{-0.74}^{+1.19}$ & $4.63_{-2.98}^{+3.67}$ & 9 \\
FRB 20250316A & 0.006700 & $9.08_{-0.19}^{+0.14}$ & $-0.82_{-0.31}^{+0.14}$ & $-9.92_{-0.39}^{+0.26}$ & $3.02_{-2.33}^{+2.95}$ & $8.01_{-4.55}^{+3.96}$ & 20 \\
\enddata
\tablecomments{Stellar masses, SFRs, sSFRs, $\tau$, and $t_{\rm age}$ are reported as the posterior median, with the 16th--84th percentile interval shown as the lower and upper posterior uncertainty. The sSFR posterior is calculated sample-by-sample as $\mathrm{sSFR}=\mathrm{SFR}/M_\star$. The parameters $\tau$ and $t_{\rm age}$ are given in Gyr.
\newline
1.~\cite{2024ApJ...971L..51B} 2.~\cite{2019Sci...365..565B} 3.~\cite{2019Sci...366..231P} 4.~\cite{2023ApJ...950..134M} 5.~\cite{2019Natur.572..352R} 6.~\cite{2020ApJ...903..152H} 7.~\cite{2024ApJ...961...99I} 8.~\cite{2022AJ....163...69B} 9.~\cite{2025PASA...42...36S} 10.~\cite{2024NatAs...8.1429C} 11.~\cite{2024ApJ...967...29L} 12.~\cite{2026ApJ..1000L..53P} 13.~\cite{2024MNRAS.532.3881R} 14.~\cite{2023ApJ...949L...3R} 15.~\cite{2024Natur.635...61S_jinshuxianyan} 16.~\cite{2025ApJS..280....6C} 17.~\cite{2026MNRAS.545f2144P} 18.~\cite{2025NatAs...9.1226C} 19.~\cite{2024MNRAS.533.3174T} 20.~\cite{2025ApJ...989L..48C}
}
\end{deluxetable*}

Table~\ref{tab:sed_comparison_summary} summarize the samples differences between this work and \cite{2025arXiv250701270L}.

\begin{deluxetable}{lcc}[!htbp]
\tabletypesize{\footnotesize}
\tablewidth{0pt}
\tablecaption{Summary of sample differences between this work and \citet{2025arXiv250701270L}\label{tab:sed_comparison_summary}}
\tablehead{\colhead{Statistic} & \colhead{Stellar mass} & \colhead{SFR}}
\startdata
Number of hosts used & 57 & 48 \\
Median offset (dex) & $+0.07$ & $-0.26$ \\
Median absolute difference (dex) & $0.12$ & $0.32$ \\
Within tolerance\tablenotemark{a} & 53/57 (93\%) & 37/48 (77\%) \\
\enddata
\tablenotetext{a}{The adopted tolerances are $|\Delta\log M_\star|\leq 0.3$ dex for stellar mass and $|\Delta\log\mathrm{SFR}|\leq 0.5$ dex for SFR.}
\tablecomments{Differences are defined as $\Delta\log X=\log X_{\mathrm{ours}}-\log X_{\mathrm{lit}}$, where $X$ denotes stellar mass or SFR. The median offset is $\mathrm{median}(\Delta\log X)$, and the median absolute difference is $\mathrm{median}(|\Delta\log X|)$. All logarithms are base ten. The SFR statistics include only hosts with reported central values above $0.01\,M_\odot\,\mathrm{yr}^{-1}$ in both studies.}
\end{deluxetable}

%% For this sample we use BibTeX plus aasjournalv7.bst to generate the

\bibliography{main}{}
\bibliographystyle{aasjournalv7}



\end{document}